\documentclass[preprint,12pt,authoryear]{elsarticle}

\usepackage{amsmath,amssymb,amsfonts,bm}
\usepackage{graphicx}
\usepackage{booktabs}
\usepackage{multirow}
\usepackage{array}
\usepackage{tabularx}
\usepackage{float}
\usepackage{placeins}
\usepackage{xcolor}
\usepackage{enumitem}
\usepackage{caption}
\usepackage{subcaption}
\usepackage[colorlinks=true,linkcolor=blue!60!black,citecolor=blue!60!black,urlcolor=blue!60!black]{hyperref}
\usepackage[a4paper,margin=2.5cm]{geometry}
\newcommand{\cs}{CS}
\newcommand{\gtcs}{GeoTransolver-CS}
\newcommand{\relltwo}{\mathrm{Rel}L_2}
\newcommand{\vect}[1]{\bm{#1}}

\journal{Computer Methods in Applied Mechanics and Engineering}

\begin{document}

\begin{frontmatter}

\title{Where local geometry matters: a curvature-gated neighbourhood switch for transformer neural operators on complex geometries}

\author[aff1]{Zhihui Li\corref{cor1}}
\ead{zhihui.li@liverpool.ac.uk}
\author[aff1]{Yuling Han}
\author[aff1]{Zhibin Yu}
\cortext[cor1]{Corresponding author}
\affiliation[aff1]{organization={Department of Mechanical and Aerospace Engineering, School of
            Engineering, University of Liverpool},
            city={Liverpool},
            country={United Kingdom}}

\begin{abstract}
Geometry-aware transformer neural operators such as GeoTransolver, increasingly used as
fast flow surrogates on complex geometries, encode local geometry at fixed radii,
identically at every point, and so overlook where the prediction actually fails. We show
that the error concentrates where the wall bends: on DrivAerNet++ cars, the 44\% of
surface points marked by a bending indicator carry 84--87\% of the validation squared
error, against 42\% for point density. We therefore introduce the curvature switch, a new method for pointwise scale selection in multi-scale encoding. The switch uses local geometry alone to determine where a finer encoding scale is needed. A normal-based bending
indicator on the full-resolution mesh, thresholded by Otsu's method, selects the bent
points; there, small full-mesh neighbourhoods replace the redundant coarse scales of
GeoTransolver or are added to the tokens of Transolver, while all other points keep their
inputs. On four datasets of external and internal flows, cars (CarBench), aircraft
(SHIFT-Wing, BlendedNet++) and an axial fan (faNN), against Transolver and AB-UPT trained
identically, a switched model is the most accurate in 14 of 15 dataset--channel pairs. In
GeoTransolver the switch lowers the relative $L_2$ error by 7.8--31.4\% for all six fields
on faNN, by 1.4--11.7\% for aircraft skin friction and by 3.4\% on CarBench, the best
result under the benchmark protocol for a full-geometry variant; in Transolver it lowers
every error on BlendedNet++ by 20--25\%. The switch thus offers a simple, transferable route to more
efficient flow prediction for complex engineering design.
\end{abstract}


\end{frontmatter}

\section{Introduction}
\label{sec:intro}

Neural surrogates of computational fluid dynamics (CFD) promise field predictions in
milliseconds where a Reynolds-averaged Navier--Stokes (RANS) solution takes hours, which
makes them attractive inside design loops for vehicles, aircraft and turbomachinery.
For three-dimensional industrial geometries the leading surrogates are transformers that
operate directly on point clouds or mesh vertices: Transolver
\citep{wu2024transolver} and Transolver++ \citep{luo2025transolverpp} aggregate points into
learned physical slices, the anchored-branched universal physics transformer AB-UPT
\citep{alkin2025abupt} attends from output points to a small set of anchor tokens and to a
pooled geometry encoding, and GeoTransolver \citep{geotransolver} adds to Transolver a
geometry context and local features built from ball queries at several radii. On the
1,154 test cars of CarBench, the best of these models reach relative $L_2$ errors of about
0.15 in surface pressure and differ from one another by only a few per cent
\citep{carbench}.

The local features of GeoTransolver illustrate a design choice shared by most of these
models: local geometry enters through neighbourhood queries at a fixed set of radii,
evaluated in the same way at every point. Two observations motivate this paper. First,
the error of a trained surrogate is far from uniform over the surface. On the
DrivAerNet++ cars of CarBench \citep{elrefaie2024drivaernetpp,carbench}, the points where
the wall bends --- edges, wheel arches, mirrors, the junction of the windscreen and the
roof --- carry most of the squared error of a GeoTransolver baseline
(Section~\ref{sec:carbench}). Second, the neighbourhoods that are supposed to describe
local geometry often do not: with the hash-grid ball query used in practice, only the
smallest of the six default radii returns the nearest points, while the larger ones
return one-sided samples of distant points (Section~\ref{sec:method:native}). Most of the
model's local capacity is therefore spent where little error remains, and the fine
geometry of the full CFD mesh, which is available for every case, is not used where it
would matter.

We propose a curvature switch (\cs) that addresses both observations with a single,
parameter-neutral change to the local feature extractor. A bending indicator, computed
from the normals of the full-resolution mesh, marks the points where the wall bends;
its threshold is fitted on the training geometries by Otsu's method \citep{otsu1979}, so
that the gate depends on geometry alone. At bent points, two of the six neighbourhood
scales --- those that duplicate the information of a larger scale --- are replaced by two
small balls holding the 8 and 32 nearest vertices of the full mesh, encoded from their
relative positions and normals. At all other points the model receives exactly the
inputs of the baseline. 
Because the gate and the small balls depend on geometry alone, the switch is not tied to
GeoTransolver: in a backbone without local features, such as Transolver, the small-ball
features of bent points are added to their tokens, and the tokens of all other points are
left as they are.

We test the switch on four datasets that cover both external and internal flows: three
external flows around a car, wing-body configurations and blended-wing-body aircraft, and
the internal flow through an axial-fan passage --- with surface and volume targets and very
different gate statistics: car surface pressure on
CarBench \citep{carbench}, surface pressure and skin friction on the SHIFT-Wing
wing-body configurations \citep{shiftwing}, surface pressure and skin friction on the
BlendedNet++ blended-wing-body aircraft \citep{blendednetpp}, and the full RANS flow
field in the passage of an axial fan, faNN \citep{fann}. Every comparison is paired: the
same test cases and points are scored for both models, and differences are reported with
bootstrap intervals over cases \citep{efron1993bootstrap}, the share of cases that
improve, and the split of the change between bent and flat points. On the three datasets
without a fixed public protocol we also train Transolver and AB-UPT through the same data
pipeline and recipe, so that the switched model is compared not only with its own
baseline but with the strongest reference architectures under identical conditions. We
add the switch to Transolver on the two aircraft datasets to test whether it carries over
to another backbone.

The contributions of the paper are the following:
\begin{enumerate}[leftmargin=*,label=(\roman*)]
\item An error-location analysis of a geometry-aware transformer, showing that a
geometry-only bending gate locates the error concentration (44\% of the points, 84--87\%
of the squared error on CarBench) far better than a point-density criterion, and that the
default neighbourhood scales are largely non-local.
\item The curvature switch: a geometry-only modification that routes the full-resolution
mesh to bent points and leaves flat points untouched, either in place of redundant native
scales (GeoTransolver, 0.04\% more parameters) or added to the tokens of a backbone
without local features (Transolver, 0.5\%).
\item An evaluation on four datasets with paired statistics that attribute every change to
the gated and the flat points, against Transolver and AB-UPT trained through the same
pipeline. A switched model is the most accurate model trained under the same protocol in
14 of the 15 dataset--channel pairs. On Transolver the switch carries over for skin friction on SHIFT-Wing
and improves every channel on BlendedNet++.
\end{enumerate}

Section~\ref{sec:related} reviews related work. Section~\ref{sec:method} recalls
GeoTransolver and defines the bending indicator, the gate and the switch.
Section~\ref{sec:setup} describes the datasets, the reference models and the evaluation
protocol. Sections~\ref{sec:carbench}--\ref{sec:fann} report the results on each dataset.
Section~\ref{sec:discussion} discusses when the switch helps and when it fails, and Section~\ref{sec:conclusions} concludes.
\section{Related work}
\label{sec:related}

\paragraph{Neural surrogates for CFD on general geometries}
Graph networks operate on the simulation mesh and pass messages along its edges
\citep{pfaff2021meshgraphnets}; neural operators learn maps between function spaces and
were extended to irregular domains by learned deformations or latent grids
\citep{li2021fno,li2023geofno,li2023gino}. For three-dimensional automotive and aerospace
flows with $10^5$--$10^8$ mesh points, point-based transformers have become the method of
choice. Transolver \citep{wu2024transolver} projects points onto a small number of learned
slices, applies attention among the slices and broadcasts the result back, which gives
linear cost in the number of points; Transolver++ \citep{luo2025transolverpp} sharpens the
slice assignment and scales to millions of points. GNOT \citep{hao2023gnot} uses
heterogeneous normalised attention. The universal physics transformer UPT
\citep{alkin2024upt} encodes the domain into a fixed latent set; AB-UPT
\citep{alkin2025abupt} splits geometry encoding and field decoding into branches, pools the
geometry onto supernodes, and lets a subset of output points act as anchors that all other
points attend to. DoMINO \citep{ranade2025domino} combines multi-scale local and global
geometry encodings. GeoTransolver \citep{geotransolver} augments Transolver's attention with
a geometry context and multi-scale local features from ball queries, and reports lower
errors than these models on most of its metrics on DrivAerML, SHIFT-SUV and SHIFT-Wing.

\paragraph{Benchmarks}
DrivAerNet++ \citep{elrefaie2024drivaernetpp} provides about 8,000 car designs with RANS
solutions; CarBench \citep{carbench} fixes a training protocol (split, 10,000 sampled
surface points per car, recipe and metrics) and reports eleven architectures, from
PointNet \citep{qi2017pointnet} and RegDGCNN \citep{elrefaie2024drivaernet} to the
Transolver family, TripNet \citep{chen2025tripnet} and AB-UPT. DrivAerML
\citep{ashton2024drivaerml}, the Luminary SHIFT datasets \citep{shiftwing} and AirfRANS
\citep{bonnet2022airfrans} cover other vehicle and wing configurations; BlendedNet and
BlendedNet++ \citep{blendednet,blendednetpp} provide blended-wing-body aircraft over a wide
flight envelope. Turbomachinery has received less attention; the faNN dataset \citep{fann}
provides three-dimensional RANS solutions in the passage of axial-fan rotors.

\paragraph{Local geometry in point networks}
Multi-scale ball queries were introduced by PointNet++ \citep{qi2017pointnetpp}; dynamic
graph convolutions build $k$-nearest-neighbour graphs in feature space
\citep{wang2019dgcnn}; point transformers apply attention within local neighbourhoods
\citep{zhao2021pointtransformer}. Curvature and normal-variation descriptors are classical
in geometry processing, and adaptive sampling that concentrates points where the surface
bends is common in mesh generation. In CFD surrogates, local refinement is usually
inherited from the simulation mesh, which is graded towards walls and, in
solution-adaptive meshes, towards shocks. To our knowledge, no geometry-aware transformer
surrogate decides from the geometry alone where to spend fine local features, nor keeps the
inputs of the remaining points unchanged so that the effect of the change can be
attributed.
\section{Method}
\label{sec:method}

\subsection{Problem setting and GeoTransolver}
\label{sec:method:gt}

Each case $m$ consists of a geometry, given by the vertices $\mathcal{V}_m$ of the
full-resolution CFD mesh with unit normals, a vector of global flow conditions
$\vect{c}_m$ (for example angle of attack, Mach and Reynolds numbers, or rotation speed
and outlet pressure), and target fields $\vect{y}(\vect{x})\in\mathbb{R}^{d}$ at query
points $\vect{x}$: surface points for surface fields, or volume nodes for volume fields.
A surrogate $f_\theta$ maps the query points with their per-point inputs, the geometry and
$\vect{c}_m$ to predictions $\hat{\vect{y}}$. Per-point inputs are the
position and the normal on surfaces; in volumes they are the position, the distance to the
nearest wall point and the unit direction to it.

GeoTransolver \citep{geotransolver} embeds every query point by a multilayer perceptron
(MLP) of its per-point inputs, concatenated with local features, and processes the
embeddings by $L$ geometry-aware layers (GALE). Each GALE layer assigns points softly to
learned slices, as in Transolver \citep{wu2024transolver}, applies self-attention among
slice tokens and cross-attention from slice tokens to a context built from the geometry
and the global conditions, and broadcasts the result back to the points. The local
features come from ball queries at $S$ radii $r_1<\dots<r_S$. For scale $s$, the query
returns up to $K_s$ geometry points $\vect{p}_{1},\dots,\vect{p}_{K_s}$ within $r_s$ of
$\vect{x}$, zero-filled when fewer exist, and a scale-specific MLP $\psi_s$ maps their
flattened coordinates to a feature vector,
\begin{equation}
\vect{F}_s(\vect{x}) = \psi_s\big(\vect{p}_1,\dots,\vect{p}_{K_s}\big)\in\mathbb{R}^{h},
\qquad s=1,\dots,S,
\label{eq:native}
\end{equation}
and the $S$ features are concatenated. The same extractors, applied in the opposite
direction, give the local part of the context: there each geometry point collects the
query points within $r_s$, and the resulting features are tokenised into the context. $S$
and $h$ are network hyperparameters without physical meaning: $S$ is the number of radii
(neighbourhood scales) and $h$ the length of the feature vector that each scale
contributes. With the default $S=6$ scales and $h=32$ the GALE width is
$256+6\times 32=448$; with $L=4$ layers the model has 6.16~M parameters, the size of the
AB-UPT model reported on CarBench \citep{carbench}.

\subsection{What the native local features see}
\label{sec:method:native}

The radii are $r_s\in\{0.01,0.05,0.25,1.0,2.5,5.0\}$ in normalised coordinates, with
$K_s\in\{4,8,16,64,128,256\}$. In the PhysicsNeMo implementation used here, the ball
query uses a hash grid that returns the first $K_s$ points found within $r_s$. We measured what each scale returns on 300 CarBench training
cars (\ref{app:neighbourhoods}). Only the smallest scale is local: it returns the query
point itself in 87\% of cases and 81\% of its points are among the nearest ones. From
$r=0.05$ upwards the query point is never returned, the median neighbour distance grows to
0.23~m at $r=0.05$, 1.26~m at $r=0.25$ and about 1.9~m for $r\ge1$, and the mean unit
offset of the neighbours is far from zero (for instance $(-0.26,-0.25,-0.43)$ at
$r=0.05$): the neighbourhoods are one-sided samples of distant geometry. The 1.0 and 2.5
scales return statistically the same information as the 5.0 scale. Local geometry at the
centimetre scale of edges and fillets therefore enters the model only through the smallest
scale, with four points.

\subsection{Bending indicator}
\label{sec:method:bending}

For a mesh vertex or surface point $\vect{x}$ with unit normal $\vect{n}(\vect{x})$, let
$B_\rho(\vect{x})$ be the set of full-mesh vertices within distance $\rho$. The bending
indicator is
\begin{equation}
b_\rho(\vect{x}) = 1-\frac{1}{|B_\rho(\vect{x})|}\sum_{\vect{v}\in B_\rho(\vect{x})}
\vect{n}(\vect{x})\cdot\vect{n}_{\vect{v}} .
\label{eq:bending}
\end{equation}
It is zero on a plane and $1/2$ on the line of a right-angled edge. On a sphere of radius
$R$ sampled uniformly it is $\rho^2/(4R^2)$ to leading order in $\rho/R$: the normals of
two points a distance $s$ apart differ by an angle of about $s/R$, so
$1-\vect{n}\cdot\vect{n}_{\vect{v}}\approx s^2/(2R^2)$, whose mean over a disc of radius
$\rho$ is $\rho^2/(4R^2)$. The indicator thus grows with the square of the curvature
$1/R$ and is small wherever $R\gg\rho$; it uses only vertex positions and
normals, which every surface mesh provides, and needs no surface parametrisation.

\subsection{Gate}
\label{sec:method:gate}

The gate marks a point as bent when
\begin{equation}
g(\vect{x}) = \mathbf{1}\left[\log\big(b_\rho(\vect{x})+\epsilon\big)>\tau\right],
\label{eq:gate}
\end{equation}
where $\mathbf{1}[\cdot]$ is the indicator function (1 if the condition holds, 0 otherwise),
with $\epsilon=10^{-4}$ and $\tau$ the Otsu threshold \citep{otsu1979} of
$\log(b_\rho+\epsilon)$ over the points of the training geometries. Otsu's threshold
maximises the between-class variance $\sigma_B^2$; its separability
$\eta=\sigma_B^2/\sigma_T^2\in[0,1]$, the share of the total variance explained by the two
classes, measures how bimodal the distribution is ($\eta=2/\pi\approx0.64$ for a single
Gaussian). The scale $\rho$ is tied to the size of the smallest geometric features: 30~mm
on the cars, 10~mm on the blended-wing bodies of 1~m chord, one per cent of the tip radius
on the fan, and, on the wing-body configurations, the candidate between 25 and 200~mm with
the largest separability on the training geometries (Table~\ref{tab:datasets}). The
separability changes little within a factor of two of these scales (0.78--0.80 on
CarBench, 0.76--0.78 on SHIFT-Wing, 0.90--0.94 on BlendedNet++, 0.93--0.96 on faNN). The threshold and the scale are fitted once, on training
geometry only; no field data enter the gate.

For volume data the gate is transferred from the wall to the flow: a volume node $\vect{x}$
is gated when its nearest wall vertex $\vect{v}^*(\vect{x})$ is bent and the node lies
within $\rho$ of the wall,
\begin{equation}
g(\vect{x}) = g\big(\vect{v}^*(\vect{x})\big)\;\mathbf{1}\left[d(\vect{x})\le\rho\right],
\label{eq:gate_volume}
\end{equation}
where $d$ is the wall distance. Again every quantity comes from geometry.

\subsection{Small balls on the full mesh}
\label{sec:method:balls}

At a gated point, two small balls collect the $k\in\{8,32\}$ nearest vertices of the full
mesh. Their radii $r^{(k)}$ are the medians, over the bent points of the training
geometries, of the distance to the $k$-th nearest vertex; neighbours farther than
$r^{(k)}$ are masked. Each neighbour $\vect{v}_j$ of a point $\vect{x}_i$ is described by
\begin{equation}
\vect{e}_{ij}=\left(\frac{\Delta\vect{x}_{ij}}{r^{(k)}},\;\frac{|\Delta\vect{x}_{ij}|}{r^{(k)}},\;
\vect{n}_i\cdot\vect{n}_j,\;\frac{\Delta\vect{x}_{ij}\cdot\vect{n}_i}{|\Delta\vect{x}_{ij}|}\right)
\in\mathbb{R}^{6},\qquad \Delta\vect{x}_{ij}=\vect{v}_j-\vect{x}_i,
\label{eq:edge}
\end{equation}
that is, the scaled relative position and distance, the agreement of the normals and the
elevation of the neighbour above the tangent plane. A per-edge encoder
$\phi_k:\mathbb{R}^6\to\mathbb{R}^h$ (linear, GELU, linear, $\tanh$) is averaged over the
unmasked neighbours,
\begin{equation}
\vect{G}_k(\vect{x}_i)=\frac{1}{|\mathcal{N}_k(\vect{x}_i)|}\sum_{j\in\mathcal{N}_k(\vect{x}_i)}
\phi_k(\vect{e}_{ij}).
\label{eq:ball}
\end{equation}
Here $\mathcal{N}_k(\vect{x}_i)$ is the set of the unmasked neighbours of $\vect{x}_i$, the
vertices among its $k$ nearest that lie within $r^{(k)}$, and $|\mathcal{N}_k(\vect{x}_i)|$
their number, so that $\vect{G}_k$ is the mean of the encoded edges.
Unlike the native extractor, Eq.~\eqref{eq:ball} is invariant to the order of the
neighbours and to translations, and it sees the normals of the full mesh.

\subsection{The switch}
\label{sec:method:switch}

\begin{figure}[t]
\centering
\includegraphics[width=\textwidth]{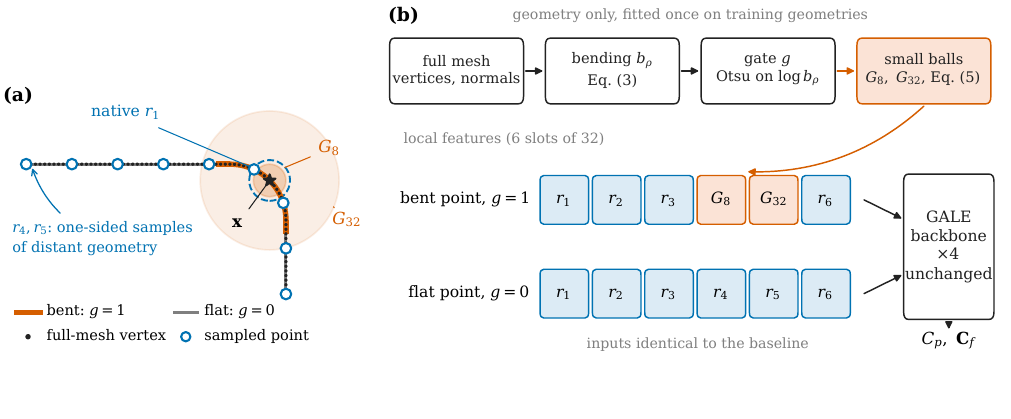}
\caption{The curvature switch inside GeoTransolver's local feature extractor. (a) Cross
section of a rounded edge: full-mesh vertices, the sampled points the native extractor
reads, and the gate computed from the bending indicator (bent segment in orange); at the
query point $\vect{x}$, the native $r_1$ ball (dashed) and the two small balls of its 8 and
32 nearest vertices. The native scales $r_4$ and $r_5$ return one-sided samples of distant
geometry (Section~\ref{sec:method:native}). (b) At bent points slots 4 and 5 hold the
small-ball features; at flat points all six slots are native, so the model sees exactly
the baseline inputs. The gate is computed from geometry alone.}
\label{fig:method}
\end{figure}

The switch keeps all $S$ native scales and replaces the two redundant ones, $r_4=1.0$ and
$r_5=2.5$, at gated points only:
\begin{equation}
\vect{F}^{\cs}_s(\vect{x})=
\begin{cases}
\vect{G}_{8}(\vect{x}) & s=4,\ g(\vect{x})=1,\\
\vect{G}_{32}(\vect{x}) & s=5,\ g(\vect{x})=1,\\
\vect{F}_s(\vect{x}) & \text{otherwise.}
\end{cases}
\label{eq:switch}
\end{equation}
The width of every layer is unchanged; the network gains the two encoders $\phi_8,\phi_{32}$
(2,560 parameters on CarBench). At a flat point the inputs of the backbone are identical to
the baseline's, so any change of the prediction there comes through the shared weights.
Figure~\ref{fig:method} summarises the construction.

\paragraph{Backbones without local-feature slots}
\label{sec:method:other}
Transolver \citep{wu2024transolver} has no local features to switch. To add the switch to it, the
two small-ball features of a gated point are concatenated, mapped linearly to the token
width $d$ and added to the point's token $\vect{t}(\vect{x})$ after Transolver's input MLP:
\begin{equation}
\vect{t}^{\cs}(\vect{x})=\vect{t}(\vect{x})
+g(\vect{x})\,\bigl(\vect{W}\,[\vect{G}_{8}(\vect{x});\vect{G}_{32}(\vect{x})]+\vect{b}\bigr),
\qquad \vect{W}\in\mathbb{R}^{d\times 64}.
\label{eq:switch_tokens}
\end{equation}
The gate, the small balls and their encoders are those of \gtcs{}, and the tokens of flat
points are exactly Transolver's. Nothing is replaced, since there are no native local
features; with $d=448$ the model gains 31,680 parameters (29,120 for the map, 2,560 for the
encoders).

For volume data (faNN), the query points are flow nodes and the geometry points are wall
vertices. A gated flow node collects its 8 and 32 nearest wall vertices without a radius
cut, with $\vect{n}_i$ in Eq.~\eqref{eq:edge} replaced by the normal of its nearest wall
vertex and $r^{(k)}$ by the medians of the $k$-th neighbour distance over gated training
nodes. In the geometry context, where GeoTransolver lets each wall vertex collect the flow
nodes within each native radius, the two replaced scales of a bent wall vertex collect
instead its nearest other wall vertices within the radii of Section~\ref{sec:method:balls}.
This is a deliberate change: the small balls are meant to describe the full-resolution
wall, which the flow nodes do not resolve. The two paths have separate encoders. No small
ball contains flow nodes; the flow nodes still reach the context of bent wall vertices
through the four remaining native scales, and wall and flow exchange information by
attention, as in the baseline.

\subsection{Implementation and cost}
\label{sec:method:cost}

The bending, the gate and the neighbour lists depend on geometry only and are computed once
per case before training (\ref{app:implementation}). When the full mesh is too large to
store the neighbour lists (BlendedNet++), they are computed on the GPU in each forward pass
by an exact chunked nearest-neighbour search. On CarBench the switched model trains at the
same speed as the baseline (about 5.9~min per epoch on one GH200); on BlendedNet++, where
the neighbours are recomputed every step, a step takes about twice as long.
Table~\ref{tab:cost} in \ref{app:implementation} lists parameters, step times and memory
for all models and datasets.
\section{Datasets, reference models and protocol}
\label{sec:setup}

\subsection{Datasets}
\label{sec:setup:data}

Table~\ref{tab:datasets} summarises the four datasets. They cover external flows (a car,
wing-body configurations, blended-wing-body aircraft) and an internal flow (the passage of
an axial fan), and were chosen to differ in flow type, target, mesh and, importantly for the
switch, in how selective the bending gate is.

\paragraph{CarBench (DrivAerNet++)}
DrivAerNet++ \citep{elrefaie2024drivaernetpp} contains RANS solutions around parametric
DrivAer car bodies with fastback, notchback and estate rear ends. We follow the CarBench
protocol \citep{carbench} exactly: the official split, the same fixed sample of 10,000
surface points per car (drawn with CarBench's seed and file order), the same normals, the
surface pressure as the only target, and CarBench's metric definitions; two training
cars without a solution file are skipped (5,817 instead of 5,819). The full surface meshes
have a median of 444,750 vertices; the switch reads them for the gate and the small balls,
so it is a full-geometry variant in CarBench's terminology.

\paragraph{SHIFT-Wing}
SHIFT-Wing \citep{shiftwing} contains RANS solutions around wing-body configurations
derived from the NASA Common Research Model \citep{vassberg2008crm}, with varying planform,
angle of attack and Reynolds number, on solution-adaptive surface meshes of about 1.6
million vertices. As in \citet{geotransolver}, we use 1,698 cases (1,138 at Mach 0.5 and
560 at Mach 0.85), split 80/10/10 per Mach number; since the split of
\citet{alkin2025abuptaero} is not public, ours is drawn with a fixed seed. Each case is
represented by a fixed random sample of 100,000 mesh vertices, which serve as query and
geometry points for all models. Targets are the pressure coefficient $C_p$ and the skin-friction coefficient $\vect{C}_f$; the global inputs are the angle
of attack, the Mach number and $\log_{10}Re$. 

\paragraph{BlendedNet++}
The public release of BlendedNet++ \citep{blendednetpp} contains 12,490 RANS solutions
(12,492 in the benchmark paper; FUN3D, Spalart--Allmaras
\citep{spalart1992sa}) around blended-wing-body aircraft, one flight condition per
geometry, with Mach numbers 0.05-0.5 and angles of attack from $-8^\circ$ to $16^\circ$.
We use the official split (9,992 training and 2,498 test cases, against 2,500 in the
benchmark paper; the test cases are small
unmanned aircraft and lie partly outside the training envelope) and hold out 500 training
cases for validation. The surface meshes have 31,819-103,883 vertices; all of them serve
as geometry and are scored, and each training step uses a random subset of 10,000 query
vertices. Targets are $C_p$ and $\vect{C}_f$. The global inputs are the angle of attack,
the Mach number and $\log_{10}Re_L$.

\paragraph{faNN}
faNN \citep{fann} contains steady compressible RANS solutions (k--$\omega$ SST
\citep{menter1994sst}) in one blade passage of 14-blade axial-fan rotors at 7,000-15,000
rpm, from near stall to near choke, on structured meshes of 9.8 million nodes with
$y^+\approx1$. Only 295 of the 384 cases have released solutions; we split these into 225
training, 25 validation and 45 test cases, where 22 test cases belong to geometries
unseen in training and 23 to seen geometries at other operating points. Targets are the
three absolute velocity components, pressure, temperature and density at volume nodes;
per-node inputs are the position, the unsigned wall distance and the unit direction to the
nearest wall point; global inputs are the rotation speed and the outlet static pressure.
The geometry consists of the 186,510 wall nodes (hub, blade and casing) and their periodic
copies at $\pm2\pi/14$. Each training case stores a fixed random sample of 2 million
nodes, of which 200,000 are drawn per step; each test case is scored on a fixed sample of
1 million nodes.

\begin{table}[t]
\centering
\caption{Datasets and switch parameters. Shares gated are those of the training points;
$\eta$ is the Otsu separability of $\log(b_\rho+\epsilon)$ on training geometries;
$r^{(8)},r^{(32)}$ are the small-ball radii.}
\label{tab:datasets}
\footnotesize
\setlength{\tabcolsep}{4pt}
\begin{tabularx}{\textwidth}{@{}>{\raggedright\arraybackslash}p{2.6cm}*{4}{>{\raggedright\arraybackslash}X}@{}}
\toprule
 & CarBench & SHIFT-Wing & BlendedNet++ & faNN \\
\midrule
Flow & car, external & wing-body, Ma 0.5/0.85 & BWB, Ma 0.05--0.5 & fan passage \\
Targets & $C_p$ & $C_p$, $\vect{C}_f$ & $C_p$, $\vect{C}_f$ & $\vect{V}$, $p$, $T$, $\rho$ (volume) \\
Training cases & 5,817 & 1,358 & 9,492 & 225 \\
Validation cases & 1,148 & 170 & 500 & 25 \\
Test cases & 1,154 & 170 & 2,498 & 45 \\
Query points per case & 10,000 & 100,000 & 31,819--103,883 & $10^6$ (test) \\
Global inputs & -- & $\alpha$, Ma, $\log Re$ & $\alpha$, Ma, $\log Re_L$ & rpm, $p_{\mathrm{out}}$ \\
Full-mesh vertices & $4.4\times10^5$ & $1.6\times10^6$ & $3$--$10\times10^4$ & $1.9\times10^5$ (wall) \\
Gate scale $\rho$ & 30 mm & 50 mm & 10 mm & 1.8 mm \\
Separability $\eta$ & 0.79 & 0.78 & 0.93 & 0.96 \\
Share gated & 44\% & 7.9\% & 66\% & 23\% \\
$r^{(8)}$, $r^{(32)}$ & 13, 26 mm & 24, 53 mm & 3.0, 5.6 mm & 0.24, 0.41 mm$^{a}$ \\
\bottomrule
\end{tabularx}

\smallskip
\footnotesize $^{a}$ Flow-node balls; the wall-to-wall balls of the context use 0.11 and
0.28 mm.
\end{table}

\subsection{Models}
\label{sec:setup:models}

\paragraph{GeoTransolver baseline}
All GeoTransolver models use $L=4$ GALE layers, 256 hidden channels, 8 heads, 128 slices,
MLP ratio 2 and 6 local scales of Section~\ref{sec:method:native} with $h=32$
(6.16~M parameters; the switch adds 2,560). The datapipe, normalisation and loss are
those of the PhysicsNeMo external-aerodynamics example \citep{physicsnemo}, with the data
held in GPU memory.

\paragraph{Reference models}
On CarBench we compare with the eleven models of the benchmark, trained by its authors
under the same protocol \citep{carbench}. On the other three datasets no protocol fixes
the inputs, split and metric, so we train two reference models ourselves through exactly
the same pipeline as GeoTransolver: same points, per-point and global inputs, normalisation,
loss, schedule, early stopping and evaluation; only the network changes.
\begin{itemize}[leftmargin=*]
\item \emph{Transolver} \citep{wu2024transolver}, the PhysicsNeMo implementation, sized
like the GeoTransolver baseline: 4 layers at GeoTransolver's GALE width of 448, 8 heads,
128 slices, MLP ratio 2 (6.12~M parameters). The global inputs are broadcast to every
point and enter the input MLP with the per-point inputs.
\item \emph{AB-UPT} \citep{alkin2025abupt}, re-implemented after the surface-only model of
CarBench (width 192, 3 heads, supernode pooling followed by one transformer block in the
geometry branch, one cross-attention block and eleven anchor-attention blocks in the field
branch, rotary position embeddings; 6.01~M parameters in CarBench's configuration). We
sample 65,536 geometry points, 16,384 supernodes and 16,384 anchors per case (CarBench:
16,384, 1,024 and 512). Supernode
pooling uses the 32 nearest geometry points instead of a radius query, and the per-point
inputs beyond the position and the global inputs are added to each output token by a
linear map and a two-layer MLP, so that AB-UPT receives the same information as the other
models (6.05~M parameters). Details are given in \ref{app:abupt}.
\end{itemize}
On SHIFT-Wing and BlendedNet++ we also train Transolver with the switch
(Section~\ref{sec:method:other}; 6.15~M parameters), from the same initial weights as the
Transolver reference.

\subsection{Training and evaluation protocol}
\label{sec:setup:protocol}

All models follow the Transolver++ recipe described in the first version of CarBench
\citep{carbench}: effective batch of 8 cases, up to 200 epochs, step decay of the learning
rate by 0.1 every 50 epochs, gradient clipping at 1.0, mean squared error on normalised
targets, and early stopping with a patience of 50 epochs on the validation loss; the
checkpoint with the lowest validation loss is evaluated. The GeoTransolver models and
Transolver use Adam with a learning rate of $10^{-3}$; AB-UPT uses AdamW with a learning
rate and weight decay of $10^{-4}$. CarBench trains its AB-UPT from scratch with a
different recipe (Lion, learning rate $5\times10^{-5}$, weight decay 0.05, 30 epochs); we
keep one protocol for all models instead. Each model is trained once (seed 0) on one NVIDIA GH200 GPU of the Isambard-AI
system \citep{isambardai}; Table~\ref{tab:hyper} lists the settings. There are two exceptions, both to fit the time budget: AB-UPT on SHIFT-Wing and
BlendedNet++, which after epoch 6 was continued from its checkpoint on four GPUs with two
accumulation steps each, the same effective batch of 8; and Transolver with the switch on
BlendedNet++, trained in the same way from the start.

\paragraph{Metrics}
The primary metric is the relative $L_2$ error averaged over the $M$ test cases,
\begin{equation}
\relltwo = \frac{1}{M}\sum_{m=1}^{M}
\frac{\lVert\hat{\vect{y}}_m-\vect{y}_m\rVert_2}{\lVert\vect{y}_m\rVert_2},
\label{eq:rell2}
\end{equation}
computed per output channel over the scored points of each case, as in CarBench. We also
report the coefficient of determination $R^2$, the mean squared error and the mean absolute
error, pooled over all test points. For channels with a large mean (pressure, temperature
and density on faNN) the relative error is small in absolute terms, and $R^2$ is the more
informative pooled measure.

\paragraph{Paired statistics}
Two models are compared on the same test cases and points. We resample the test cases
2,000 times with replacement, stratified by case type where one is defined (car body type
on CarBench, seen or unseen geometry on faNN), recompute every metric for both
models on each resample, and report the 95\% percentile interval of the difference and
$P(\text{better})$, the share of resamples in which the candidate is better. A change is
called significant when its 95\% interval excludes zero, i.e.\ when the whole interval lies
on one side of zero, and not significant (n.s.) otherwise. We also report
the share of test cases whose relative error decreases and split the change of the summed
squared error between gated and other points, and on faNN between wall-distance bands.
\section{Results on CarBench}
\label{sec:carbench}

\subsection{Where the error is}
\label{sec:carbench:premise}

\begin{figure}[t]
\centering
\includegraphics[width=\textwidth]{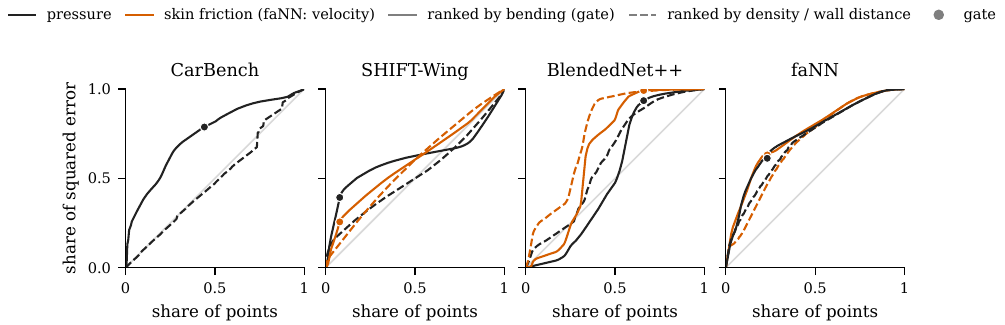}
\caption{Error concentration of the GeoTransolver baseline on the test sets. The test
points of all cases are sorted by the bending indicator, most strongly bent first (solid;
faNN: gated nodes first, then by wall distance), or by point density, densest first
(dashed; faNN: by wall distance alone). A point $(x,y)$ on a curve means that the first
fraction $x$ of the points carries the fraction $y$ of the baseline's total squared error.
The grey diagonal is what a ranking that knows nothing about the error gives; the higher a
curve lies above it, the more the error is concentrated in the first points of that
ranking. Dots: the gate, i.e.\ the share of points it marks and the share of the error they
carry. On CarBench, SHIFT-Wing
and faNN the bending ranking concentrates the error more than density or wall distance; on
BlendedNet++ the most strongly bent vertices carry less than their share of the error, and
the gate collects it only by marking two thirds of the vertices.}
\label{fig:errorlocation}
\end{figure}

Before training the switch we asked whether the bending gate locates the error of the
baseline. On 300 training cars the distribution of $\log(b_\rho+\epsilon)$ is clearly
bimodal, with Otsu separability $\eta=0.78$--$0.80$ at $\rho=15$--$120$~mm; the density of
the sampled points, the criterion of earlier multi-radius designs, gives $\eta=0.64$, the
value of a single Gaussian. On the 1,148 validation cars, the gate at $\rho=30$~mm marks
44\% of the points, which carry 84.6--87.1\% of the baseline's squared error (mean absolute
error 16.0 inside against 8.7 outside), whereas the denser half of the points carries only
42\%. On the test cars the gate marks 44\% of the points with 79\% of the squared error,
and the denser half carries 47\% (Fig.~\ref{fig:errorlocation}). The full meshes resolve these regions with a median
vertex spacing of 1.3~cm, against about 6~cm for the 10,000-point sample.

\subsection{Comparison with the CarBench models}
\label{sec:carbench:board}

Table~\ref{tab:carbench} adds the GeoTransolver baseline and the switched model to the
models reported by CarBench under the same protocol. The baseline, at 6.16~M parameters,
ties TransolverLarge (7.58~M) and is better than Transolver, Transolver++ and AB-UPT
trained from scratch. With the switch, the relative error drops to 0.1407, the lowest of
all models trained under the protocol, and the pooled $R^2$, MAE and RMSE (0.962,
11.8~m$^2$\,s$^{-2}$ and 23.4~m$^2$\,s$^{-2}$) are also the best among them. Because the switch reads the full surface mesh,
which the other entries do not use, we report it as a full-geometry variant and isolate the
role of the extra information in Section~\ref{sec:carbench:controls}. The pretrained AB-UPT
checkpoint released by its authors (relative error 0.1358) was not trained under the
CarBench protocol and is listed separately.

\begin{table}[t]
\centering
\caption{CarBench test results (1,154 cars, 10,000 points each). Rows above the line are
CarBench's models trained under its protocol, as reported in the latest version of
\citet{carbench} (main results table and, for AB-UPT from scratch, its supplementary
table); the next two rows are ours,
scored with CarBench's metric definitions on the same points. $\relltwo$ is averaged over
cars; $R^2$, MAE and RMSE are pooled (kinematic pressure $p/\rho$ in m$^2$\,s$^{-2}$, as
stored in the dataset). Bold: best of the models trained
under the protocol.}
\label{tab:carbench}
\footnotesize
\setlength{\tabcolsep}{4pt}
\begin{tabularx}{\textwidth}{@{}>{\raggedright\arraybackslash}Xrrrrr@{}}
\toprule
Model & Params (M) & $\relltwo$ & $R^2$ & MAE & RMSE \\
\midrule
PointNet \citep{qi2017pointnet} & 1.67 & 0.3803 & 0.7639 & 31.12 & 57.9 \\
FNO \citep{li2021fno} & 2.10 & 0.3016 & 0.8503 & 25.02 & 46.2 \\
Point-MAE \citep{pang2022pointmae} & 1.67 & 0.2713 & 0.8791 & 22.58 & 41.4 \\
PointNet (large) & 32.58 & 0.2436 & 0.9025 & 20.51 & 37.2 \\
RegDGCNN \citep{elrefaie2024drivaernet} & 1.44 & 0.2006 & 0.9327 & 17.41 & 30.9 \\
Point Transformer \citep{zhao2021pointtransformer} & 3.05 & 0.1909 & 0.9359 & 17.05 & 30.3 \\
TripNet \citep{chen2025tripnet} & 7.92 & 0.1623 & 0.9537 & 13.53 & 25.7 \\
Transolver++ \citep{luo2025transolverpp} & 1.81 & 0.1573 & 0.9543 & 13.65 & 25.6 \\
AB-UPT, from scratch \citep{alkin2025abupt} & 6.0 & 0.1539 & 0.9576 & 12.57 & 24.6 \\
Transolver \citep{wu2024transolver} & 2.47 & 0.1503 & 0.9577 & 12.75 & 24.6 \\
Transolver (large) & 7.58 & 0.1457 & 0.9595 & 12.18 & 24.1 \\
\midrule
GeoTransolver (ours) & 6.16 & 0.1456 & 0.9594 & 12.16 & 24.08 \\
\gtcs{} (ours, full geometry) & 6.16 & \textbf{0.1407} & \textbf{0.9617} & \textbf{11.79} & \textbf{23.39} \\
\midrule
\multicolumn{6}{@{}l}{\emph{Not trained under the protocol}} \\
AB-UPT, authors' checkpoint & 6.01 & 0.1358 & 0.9607 & 10.81 & 23.6 \\
\bottomrule
\end{tabularx}
\end{table}

\subsection{Paired comparison with the baseline}
\label{sec:carbench:paired}

\begin{figure}[t]
\centering
\includegraphics[width=\textwidth]{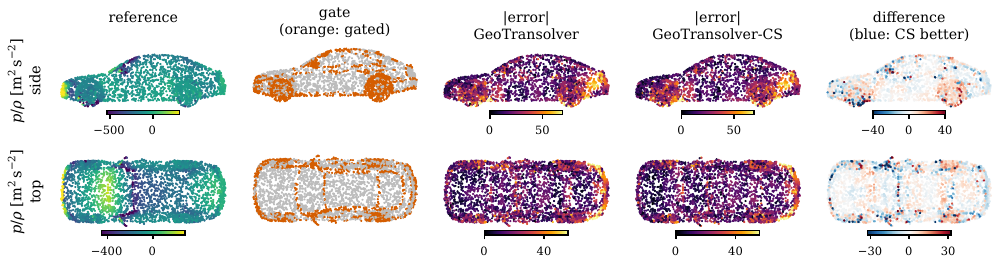}
\caption{CarBench test car F\_S\_WWC\_WM\_079, the car with the median paired change of
$\relltwo$ ($-2.5\%$), seen from the side and from above (the points of its 10,000-point
sample whose normals face the viewer). Columns: reference kinematic pressure; gate;
absolute errors $|\hat{y}-y|$ of GeoTransolver and \gtcs{} at every point, on a common
square-root colour scale; their difference
$|\hat{y}_{\mathrm{CS}}-y|-|\hat{y}_{\mathrm{GT}}-y|$ at every point, negative (blue) where
\gtcs{} is closer to the reference and positive (red) where GeoTransolver is.}
\label{fig:contours_carbench}
\end{figure}

Against its own baseline, the switch lowers the relative error by $0.00488$
($-3.4\%$; 95\% interval $[-0.00542,-0.00433]$, $P(\text{better})=1.000$), and 80.7\% of the
test cars improve. The mean absolute error drops by 3.0\%. The gain comes entirely from
the gated points: their relative error drops by 4.6\% and they account for 100\% of the
reduction of the squared error, while the error at flat points, whose inputs are those of
the baseline, does not change (difference $+0.0001$, not significant). Figure~\ref{fig:contours_carbench}
shows the test car with the median paired change: the largest changes of the error, of
both signs, lie at gated points such as the wheels, the bumpers and the edges of the roof,
and on the flat sides the error barely changes.

\subsection{Controls: information or its use?}
\label{sec:carbench:controls}

The switch uses two things the baseline does not: finer geometry and a different way of
encoding it at selected points. Table~\ref{tab:controls} separates the two. Three results stand out: (i) Built from the sampled points only, with bending and small
balls computed on the 10,000-point sample, the same architecture is \emph{worse} than the
baseline (+2.3\%); the switch on the full mesh beats it by 5.8\%, with 90.6\% of the cars
better. (ii) Giving the native model the same raw information --- each sampled point and
its 32 nearest full-mesh vertices as geometry, about 236,000 points per car --- does not help
either (+0.5\%) and makes a step five times slower (0.28~s against 0.057~s). The switch is
3.8\% better than this dense baseline (interval $[-0.00622,-0.00496]$, 84.6\% of the cars
better), with 95.5\% of the difference at gated points. The fine geometry is therefore
necessary but not sufficient: the gain requires feeding it as local balls where the wall
bends. (iii) Within the full-geometry arms, keeping the native features at flat points
matters: dropping the two coarse scales everywhere improves bent points but degrades flat
points by 1.8\%, and the switch removes that loss. Applying the small balls at every point
instead of gated points is close to the switch ($-0.7\%$ difference, 51.6\% of cars
better), a difference within the scale of training noise; the gate mainly buys a clean
attribution and lower cost.

\begin{table}[t]
\centering
\caption{CarBench controls (test $\relltwo$; baseline 0.14556). Changes are relative to
the baseline; cars better is the share of test cars with a lower relative error.}
\label{tab:controls}
\small
\begin{tabularx}{\textwidth}{@{}>{\raggedright\arraybackslash}Xrrr>{\raggedright\arraybackslash}p{3.3cm}@{}}
\toprule
Arm & $\relltwo$ & Change & Cars better & What it isolates \\
\midrule
\cs{} (switch) & 0.14068 & $-3.4\%$ & 80.7\% & full method \\
Small balls at every point (no gate) & 0.14163 & $-2.7\%$ & 81.6\% & the gate \\
Small balls at bent points, native 1.0 and 2.5 dropped everywhere & 0.14314 & $-1.7\%$ & 68.5\% & keeping flat points unchanged \\
\cs{} built from the 10,000 sampled points & 0.1489 & $+2.3\%$ & 19.8\% & same information as baseline \\
Baseline with full-mesh vertices as geometry & 0.14627 & $+0.5\%$ & 35.5\% & same information, native use \\
Density-gated small balls$^{a}$ & 0.1469 & $+0.9\%$ & 34.4\% & density instead of bending \\
\bottomrule
\end{tabularx}

\smallskip
\footnotesize $^{a}$ Two small balls added at the denser half of the sampled points, with the
backbone narrowed to keep the parameter count (6.09~M).
\end{table}

A density-based gate, the criterion of earlier multi-radius designs, does not help at all
(+0.9\%), in line with the premise analysis: on this benchmark point density is unimodal
and does not mark the error. Adding normal-aware inputs to all native scales, another
variant we tried, made the model fit the training set better but generalise worse (+2.4\%).
\section{Results on SHIFT-Wing}
\label{sec:shiftwing}

\subsection{Comparison with the reference models}

Table~\ref{tab:sw_models} compares the five models trained through the same pipeline on
the 170 test cases; Transolver with the switch is described in
Section~\ref{sec:sw:backbone}. Published SHIFT-Wing results \citep{geotransolver} cannot be placed in
this table: they report relative $L_1$ errors of the pressure of 0.021\% at Mach 0.5 and
0.081\% at Mach 0.85, values that suggest the absolute pressure, dominated by its
free-stream value, and of the wall shear stress magnitude, on a random split that is not
public.

\begin{table}[t]
\centering
\caption{SHIFT-Wing test results (170 cases, 100,000 points each): $\relltwo$ per channel,
all models trained through the same pipeline. Best value per column in bold.}
\label{tab:sw_models}
\small
\begin{tabular}{@{}lrrrrr@{}}
\toprule
Model & Params (M) & $C_p$ & $C_{f,x}$ & $C_{f,y}$ & $C_{f,z}$ \\
\midrule
Transolver & 6.12 & \textbf{0.0326} & 0.0783 & 0.0984 & 0.0860 \\
AB-UPT & 6.05 & 0.0434 & 0.0801 & 0.1077 & 0.0918 \\
GeoTransolver & 6.16 & 0.0390 & 0.0799 & 0.1043 & 0.0888 \\
\gtcs{} & 6.16 & 0.0390 & 0.0787 & 0.0994 & 0.0860 \\
\midrule
Transolver + \cs{} & 6.15 & 0.0341 & \textbf{0.0777} & \textbf{0.0963} & \textbf{0.0850} \\
\bottomrule
\end{tabular}
\end{table}

Of the four models in the upper block, Transolver has the lowest mean error in every
channel. Transolver with the switch (last row) has the lowest skin-friction error of all
five models in all three components, while plain Transolver keeps the lowest pressure
error. Paired against \gtcs{}, Transolver's advantage is clear for pressure: $C_p$ is 16.4\% lower (95\% interval 13.8--19.2\%; 88.8\%
of the cases better), overall at both Mach numbers and at flat and gated points (only the
gated points at Mach 0.85 are not significant). For skin
friction the mean differences are at most 1.1\% ($C_{f,x}$ $-0.6\%$; $C_{f,y}$ and
$C_{f,z}$ not significant) and split by region: Transolver is more accurate at flat points,
\gtcs{} at gated points, where Transolver's $C_{f,x}$ and $C_{f,y}$ errors are 5.0\% and
3.8\% higher (both intervals excluding zero), and \gtcs{} is better on most cases (72\%, 61\% and 57\% for the three
components). The switch thus wins where it acts, while the GeoTransolver backbone is
behind Transolver for pressure on this dataset. AB-UPT, trained for the full 200 epochs, is
the least accurate model on every channel. Paired against \gtcs{}, its errors are higher by
11.3\% for $C_p$ (95\% interval 7.9--14.6\%) and by 1.8\%, 8.3\% and 6.7\% for the three
skin-friction components, all intervals excluding zero; the gap is largest at gated points
($C_p$ $+16.6\%$, $C_f$ $+6.9$ to $+14.7\%$), and \gtcs{} is better on 76\% of the cases
for $C_p$ and on 91--96.5\% for skin friction.

\subsection{Paired comparison with the baseline}

\begin{figure}[t]
\centering
\includegraphics[width=\textwidth]{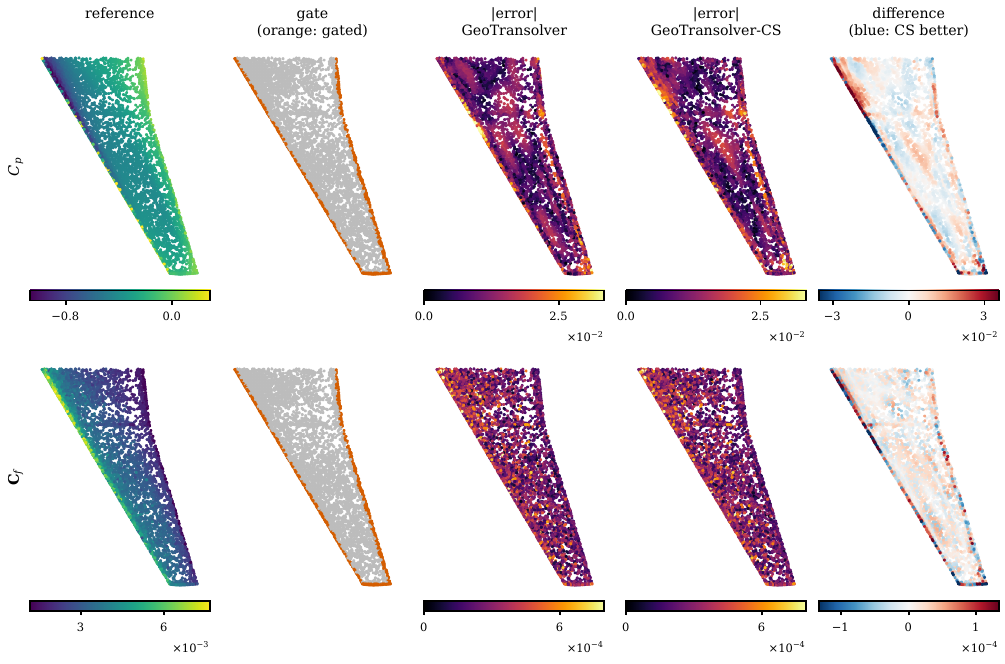}
\caption{SHIFT-Wing test case sample\_001648, the case with the median paired change
($C_p$ $-0.7\%$; $C_{f,x}$, $C_{f,y}$, $C_{f,z}$ $-1.4\%$, $-7.4\%$, $-3.2\%$): upper surface
of one wing, root at the top (the points of the 100,000-point sample). Rows: pressure
coefficient and skin-friction vector (reference: its magnitude; errors: the norm of the
error vector). Columns as in Fig.~\ref{fig:contours_carbench}.}
\label{fig:contours_sw}
\end{figure}

Table~\ref{tab:sw_paired} gives the paired comparison of the switch with its baseline.
Only 7.9\% of the points are gated, mostly at the leading and trailing edges, the wing tip
and the wing--fuselage junction, but they carry 39\% of the baseline's squared error in
$C_p$ and 17\%, 52\% and 73\% in the three skin-friction components. Skin friction
improves in all three components, by 1.4--4.7\% overall and by up to 11\% at gated
points, with 86.5--88\% of the cases better. Pressure is unchanged overall: at gated points it falls by 3.3\%, which is not
significant ($P(\text{better})=0.97$), and the pooled squared error at flat points rises
slightly. On the test case with the median paired change
(Fig.~\ref{fig:contours_sw}), the gate follows the leading and trailing edges and the tip.
Along most of the leading edge and at the tip the skin-friction error falls, while along
the trailing edge it changes in both directions; the pressure error falls along the
outboard leading edge but rises along the leading edge near the root.

\begin{table}[t]
\centering
\caption{SHIFT-Wing: \gtcs{} against GeoTransolver on the same 170 test cases. Changes
of $\relltwo$; gated and flat refer to the points where the switch is and is not active.
n.s.: not significant, the 95\% bootstrap interval of the change includes zero.}
\label{tab:sw_paired}
\small
\begin{tabular}{@{}lrrrrr@{}}
\toprule
Channel & All & 95\% interval & Gated & Flat & Cases better \\
\midrule
$C_p$ & $-0.1\%$ (n.s.) & $-3.5$ to $+3.2\%$ & $-3.3\%$ (n.s.) & $+0.8\%$ (n.s.) & 53\% \\
$C_{f,x}$ & $-1.4\%$ & $-1.9$ to $-0.9\%$ & $-8.8\%$ & $-0.1\%$ (n.s.) & 88\% \\
$C_{f,y}$ & $-4.7\%$ & $-5.7$ to $-3.5\%$ & $-11.1\%$ & $+1.1\%$ (n.s.) & 86.5\% \\
$C_{f,z}$ & $-3.1\%$ & $-3.7$ to $-2.5\%$ & $-3.7\%$ & $-1.8\%$ & 88\% \\
\bottomrule
\end{tabular}
\end{table}

\paragraph{By Mach number}
The skin-friction gains at gated points are similar at Mach 0.5 and Mach 0.85 ($C_{f,x}$:
$-8.5\%$ and $-9.4\%$; $C_{f,y}$: $-11.9\%$ and $-9.9\%$). The pressure gain at gated points
appears only at Mach 0.85 ($-6.4\%$, $P(\text{better})=0.999$; Mach 0.5: $-1.1\%$, not
significant). SHIFT-Wing meshes are adapted to the solution and refined at shocks, which
occur only in the transonic cases; since the small balls read the full adapted mesh, part
of the transonic pressure gain may come from mesh density that encodes the shock position.
The skin-friction gains, equal at both Mach numbers, are not explained by this effect. We
discuss this caveat in Section~\ref{sec:discussion}.

\subsection{The switch on another backbone}
\label{sec:sw:backbone}

To test whether the switch depends on the GeoTransolver backbone, we added it to
Transolver (Section~\ref{sec:method:other}): the same gate, small balls and encoders as
\gtcs{}, with the small-ball features added to the tokens of gated points and the tokens of
flat points left exactly as Transolver's. The run starts from Transolver's initial weights
and uses its data, recipe and single GPU. Table~\ref{tab:sw_tcs} gives the paired comparison.

\begin{table}[t]
\centering
\caption{SHIFT-Wing: Transolver + \cs{} against Transolver on the same 170 test cases
(changes of $\relltwo$; n.s.: not significant, as in Table~\ref{tab:sw_paired}).}
\label{tab:sw_tcs}
\small
\begin{tabular}{@{}lrrrrr@{}}
\toprule
Channel & All & 95\% interval & Gated & Flat & Cases better \\
\midrule
$C_p$ & $+4.7\%$ & $+2.7$ to $+6.9\%$ & $+0.8\%$ (n.s.) & $+7.6\%$ & 34.7\% \\
$C_{f,x}$ & $-0.7\%$ & $-1.0$ to $-0.5\%$ & $-5.7\%$ & $+0.2\%$ (n.s.) & 90.6\% \\
$C_{f,y}$ & $-2.1\%$ & $-2.7$ to $-1.6\%$ & $-6.0\%$ & $+1.3\%$ & 85.3\% \\
$C_{f,z}$ & $-1.2\%$ & $-1.5$ to $-0.9\%$ & $-1.8\%$ & $-0.2\%$ (n.s.) & 81.8\% \\
\bottomrule
\end{tabular}
\end{table}

For skin friction, the gated-point errors fall by 5.7\%, 6.0\% and 1.8\%
(all intervals excluding zero, and at both Mach numbers: $C_{f,x}$ $-5.2\%$ and $-6.4\%$,
$C_{f,y}$ $-6.0\%$ at both, $C_{f,z}$ $-1.1\%$ and $-3.2\%$), the flat points change by at
most 1.3\%, and 82--91\% of the cases improve. The gains are smaller than with the
GeoTransolver backbone (Table~\ref{tab:sw_paired}: $-8.8\%$, $-11.1\%$, $-3.7\%$), but the
pattern is the same, with the largest gains in $C_{f,x}$ and $C_{f,y}$, and they make
Transolver + \cs{} the most accurate model for skin friction (Table~\ref{tab:sw_models}).
For pressure, the gated points do not change overall ($+0.8\%$, not
significant); as with \gtcs{}, a gated-point gain appears only at Mach 0.85 ($-2.6\%$,
interval $-4.7$ to $-0.6\%$; Mach 0.5: $+3.6\%$). The flat points' $C_p$ error rises by
7.6\% (5.5--10.1\%; 11.2\% at Mach 0.5), so that $C_p$ is 4.7\% worse overall and better on
only 35\% of the cases. Flat inputs are unchanged, so this cost comes through the shared
weights and through Transolver's attention, which mixes the tokens of all points; with the
GeoTransolver backbone the flat-point $C_p$ change was not significant ($+0.8\%$). Even so,
Transolver + \cs{} remains 12.6\% below \gtcs{} for $C_p$.
\section{Results on BlendedNet++}
\label{sec:blendednet}
\suppressfloats[t]

\subsection{Comparison with published and reference models}

Table~\ref{tab:bn_models} lists the models of the BlendedNet++ benchmark
\citep{blendednetpp}, trained by its authors on the same 9,992 training cases and scored on
the official test set (2,500 cases in the benchmark paper, 2,498 in the public release we
score on), together with the models we trained through our pipeline. The
benchmark does not state whether its relative errors are averaged per case or computed
globally, nor how many points per case are scored; we score every vertex and average over
cases. Our Transolver row, trained under our protocol, calibrates the comparison with the
published Transolver row. The benchmark models receive the planform parameters as inputs;
ours receive the geometry itself. Skin friction $C_{f,y}$ is not reported by the benchmark.

\begin{table}[t]
\centering
\caption{BlendedNet++ test results ($\relltwo$). Upper block: published benchmark,
Full-Envelope training \citep{blendednetpp}. Lower block: our pipeline, every test vertex
scored, averaged over the 2,498 test cases. Bold: best of our pipeline per column.}
\label{tab:bn_models}
\small
\begin{tabular}{@{}lrrrrr@{}}
\toprule
Model & Params (M) & $C_p$ & $C_{f,x}$ & $C_{f,y}$ & $C_{f,z}$ \\
\midrule
PointNet & 0.92 & 0.53 & 0.95 & -- & 0.66 \\
GNOT & 2.90 & 0.66 & 0.78 & -- & 0.70 \\
Transolver & 2.82 & 0.26 & 0.65 & -- & 0.33 \\
GraphUNet & 56.67 & 0.19 & 0.42 & -- & 0.32 \\
FiLMNet & 0.80 & 0.10 & 0.32 & -- & 0.21 \\
\midrule
Transolver (ours) & 6.12 & 0.1090 & 0.2496 & 0.3200 & 0.1992 \\
AB-UPT (ours) & 6.05 & 0.0975 & 0.2185 & 0.2573 & 0.1769 \\
GeoTransolver & 6.16 & 0.1063 & 0.2392 & 0.2922 & 0.1902 \\
\gtcs{} & 6.16 & 0.1162 & 0.2112 & 0.2626 & 0.1720 \\
Transolver + \cs{} & 6.15 & \textbf{0.0853} & \textbf{0.1980} & \textbf{0.2397} & \textbf{0.1592} \\
\bottomrule
\end{tabular}
\end{table}

Transolver with the switch (Section~\ref{sec:bn:backbone}) has the lowest error of our
pipeline on all four channels: 12.5\% below AB-UPT for pressure, 6.2\% below \gtcs{} for
$C_{f,x}$, 6.8\% below AB-UPT for $C_{f,y}$ and 7.4\% below \gtcs{} for $C_{f,z}$. Among
the other four, no model is best on every channel: AB-UPT has the lowest error for
pressure (0.098) and for $C_{f,y}$ (0.257), \gtcs{} for $C_{f,x}$ (0.211) and $C_{f,z}$
(0.172), and Transolver is behind GeoTransolver on all four channels. Against the
benchmark, both switched models have lower $C_{f,x}$ and $C_{f,z}$ errors than any
published model (best published: 0.32 and 0.21); for pressure, Transolver + \cs{} (0.085)
is below the best published model, FiLMNet (0.10), AB-UPT and the GeoTransolver baseline
(0.106) are on a par with it, and \gtcs{} is worse (0.116). Our Transolver reaches 0.109 for $C_p$, against 0.26 for
the published Transolver with 2.82~M parameters and the planform parameters as inputs: the
differences of protocol, size and inputs between the two blocks of the table are larger
than the differences between architectures within either block. Paired against \gtcs{},
AB-UPT lowers $C_p$ by 16.1\% (82.5\% of the cases better) and $C_{f,y}$ by 2.0\% and
raises $C_{f,x}$ and $C_{f,z}$ by 3.4\% and 2.8\%; Transolver lowers $C_p$ by 6.1\% and
raises the three skin-friction components by 16--22\%. All these differences have 95\%
intervals that exclude zero.

\subsection{Paired comparison with the baseline}

\begin{figure}[t]
\centering
\includegraphics[width=0.85\textwidth]{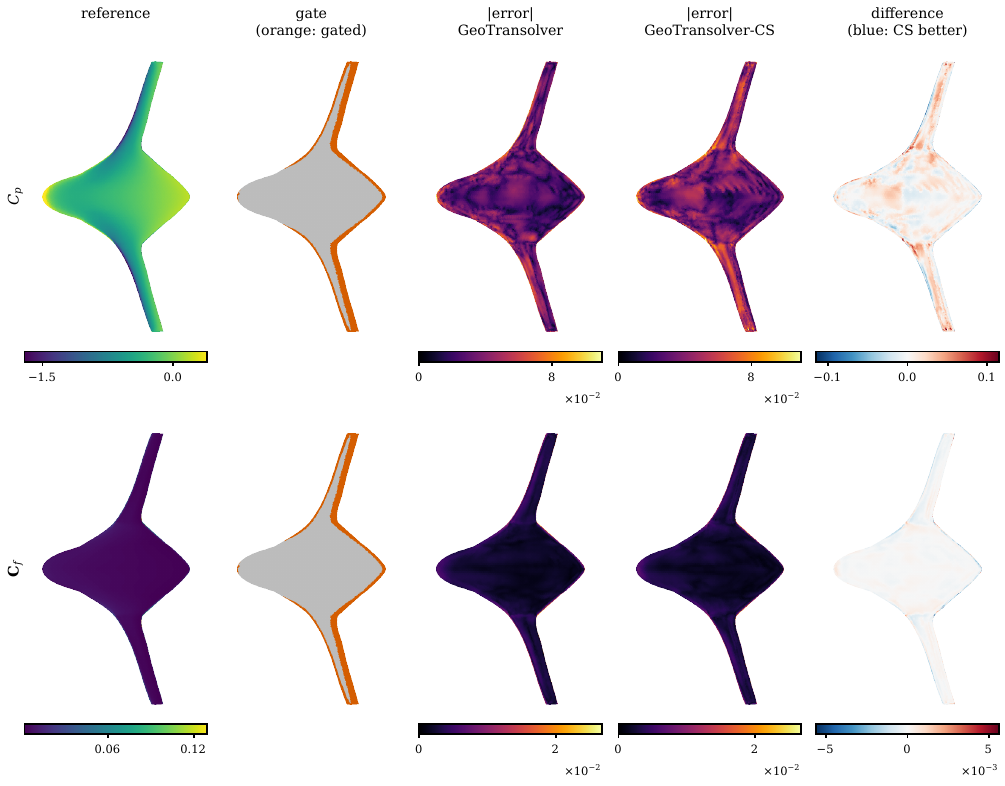}
\caption{BlendedNet++ test case test\_1644, the case with the median paired change ($C_p$
$-4.5\%$; $C_{f,x}$, $C_{f,y}$, $C_{f,z}$ $-3.2\%$, $-2.9\%$, $-7.4\%$): upper surface seen
from above, nose on the left. Rows and columns as in Fig.~\ref{fig:contours_sw}.}
\label{fig:contours_bn}
\end{figure}

The switch improves the three skin-friction components by 9.5--11.7\% (68--75\% of the
cases better) and degrades pressure by 9.3\% (29.7\% of the cases better;
Table~\ref{tab:bn_paired}). The decomposition is unusual. On this dataset the gate marks
66\% of the points, which carry 93.5\% of the baseline's squared error in $C_p$ and about
99\% in $\vect{C}_f$. At gated points skin friction improves by 10--12\%, but at flat
points, whose inputs are exactly the baseline's, every channel degrades: skin friction by
15--26\% and pressure by 42\%. On the test case with the median paired change
(Fig.~\ref{fig:contours_bn}) the gate covers the edges and most of the outer wings; the
pressure error changes in both directions over the whole surface, with the largest
increases where the outer wings meet the centre body.

\begin{table}[t]
\centering
\caption{BlendedNet++: \gtcs{} against GeoTransolver on the same 2,498 test cases
(changes of $\relltwo$).}
\label{tab:bn_paired}
\small
\begin{tabular}{@{}lrrrr@{}}
\toprule
Channel & All & Gated & Flat & Cases better \\
\midrule
$C_p$ & $+9.3\%$ & $+4.3\%$ & $+41.7\%$ & 29.7\% \\
$C_{f,x}$ & $-11.7\%$ & $-12.0\%$ & $+15.2\%$ & 74.5\% \\
$C_{f,y}$ & $-10.1\%$ & $-10.8\%$ & $+25.8\%$ & 70.7\% \\
$C_{f,z}$ & $-9.5\%$ & $-9.8\%$ & $+15.6\%$ & 68.4\% \\
\bottomrule
\end{tabular}

\smallskip
\footnotesize All differences have 95\% intervals that exclude zero.
\end{table}

As for the reason that flat points degrade, two properties of this
dataset differ from the others: the gate is not selective (two thirds of the points rather
than one in four to one in thirteen), and the body is thin, so that 81\% of the bent
vertices have a vertex of the opposite surface inside the bending ball: on this body
``bent'' largely means ``the other side is near''. The small balls reach the other side as
well: 61\% of the gated vertices have a vertex of the opposite surface (normal at more than
$120^\circ$ to their own) among their 32 nearest, 29\% among their 8 nearest, and such
vertices make up 18\% and 9\% of the two balls on average. Flat vertices have no opposite
surface within 10~mm; for 38\% of them it lies 10--20~mm away.

\subsection{The switch on another backbone}
\label{sec:bn:backbone}

\begin{figure}[!t]
\centering
\includegraphics[width=0.85\textwidth]{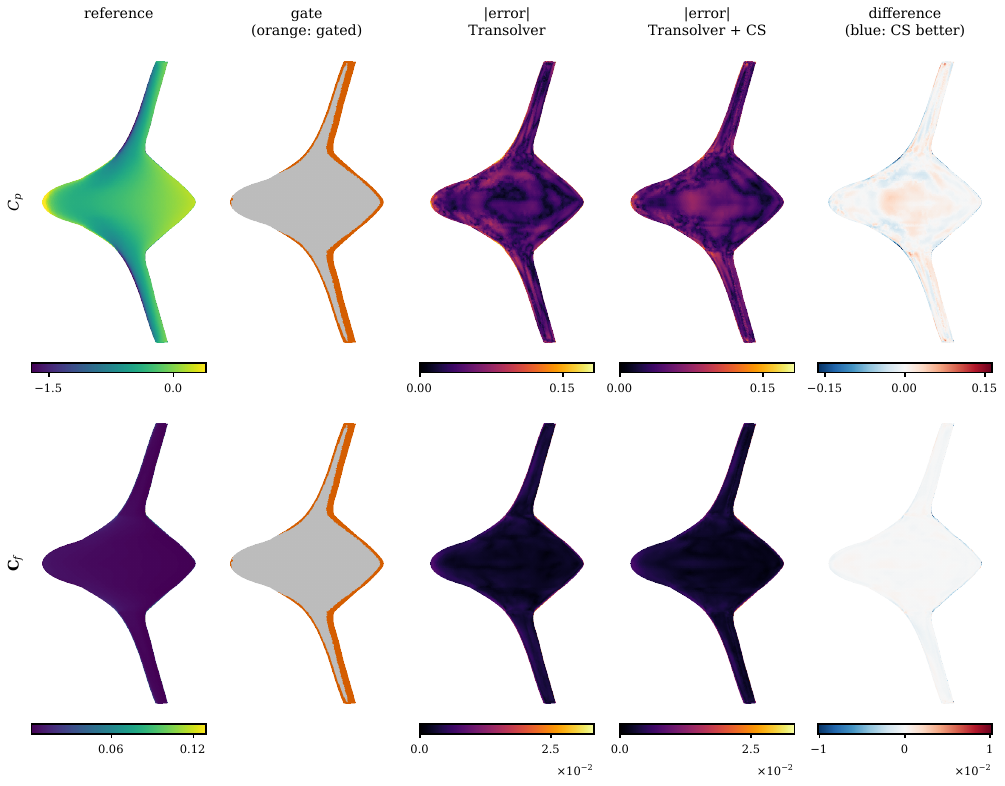}
\caption{BlendedNet++ test case test\_1644, as in Fig.~\ref{fig:contours_bn}, with
Transolver and Transolver + \cs{} (paired change over the whole case: $C_p$ $-33.8\%$;
$C_{f,x}$, $C_{f,y}$, $C_{f,z}$ $-14.9\%$, $-25.2\%$, $-14.7\%$; 51st percentile of this
pair). Gate, view, rows and columns as in Fig.~\ref{fig:contours_bn}.}
\label{fig:contours_bn_tcs}
\end{figure}

Transolver + \cs{} (Section~\ref{sec:sw:backbone}) answers a question left open above:
whether the flat-point degradation comes with the small balls on this thin body, in which
case it should reappear with another backbone, or with the GeoTransolver construction.
Paired against Transolver on the same 2,498 test cases, every channel improves by 20--25\%:
$C_p$ by 21.8\% (95\% interval 21.0--22.6\%) and the three skin-friction components by
20.7\%, 25.1\% and 20.1\%, with 88--94\% of the cases better. The gains hold at gated
points ($-20.1$ to $-25.2\%$) and at flat points ($-11.1$ to $-19.1\%$; $C_p$ $-18.0\%$).
The flat-point degradation therefore does not reappear: it belongs to the GeoTransolver
construction, in which the small balls replace two native scales at two thirds of the
points, or to its backbone, and not to the small balls themselves. That flat points, whose
inputs are unchanged, gain almost as much as gated points shows that on this dataset the
switch acts mostly through the backbone: with two thirds of the points gated, Transolver's
attention, which mixes all points, carries the small-ball information over the whole
surface.

Fig.~\ref{fig:contours_bn_tcs} shows the two Transolver models on the test case of
Fig.~\ref{fig:contours_bn}, which also lies at the median of this pair's paired change
(51st percentile). On its upper surface the pressure error of Transolver + \cs{} is 31.0\%
lower than Transolver's. The gain lies almost entirely at the gated points along the edges
($-32.5\%$), which carry 96\% of Transolver's squared pressure error on this surface; at
flat points the error hardly changes ($-1.4\%$; area-weighted $+3.7\%$, the light red on
the centre body). On the same surface \gtcs{} lowered the gated-point pressure error by
only 7.1\% and raised the flat-point error by 62\% (Fig.~\ref{fig:contours_bn}). The
skin-friction error falls by 14.7\%, at gated and flat points alike ($-14.7\%$ and
$-11.5\%$). The flat-point pressure gain thus varies between cases: it is absent here, equals
the gated-point gain on the median case of this pair, test\_0580 ($-21.1\%$ against
$-19.5\%$), and amounts to 18.0\% over the test set.

\FloatBarrier
\section{Results on faNN}
\label{sec:fann}

\subsection{Gate on the walls of a fan passage}
\label{sec:fann:gate}

On faNN the walls are the hub, the blade and the casing of the passage. The bending gate is
clean: Otsu separability is 0.93--0.96 at $\rho$ between 0.45 and 3.6~mm, and we use
$\rho=1.8$~mm, one per cent of the tip radius, so that the gate scale follows the
geometry. About half of the wall vertices are bent (63--69\% of the blade vertices), and
23\% of the volume nodes lie within $\rho$ of a bent wall. The premise holds: within 1~mm of
the walls lie 58\% of the nodes and 79\% of the baseline's squared error, and there nodes
near bent walls have two to three times the error of nodes at the same distance from flat
walls (up to ten times for $V_y$); beyond 1~mm the ratio is about one.

\subsection{Comparison with the reference models}

\begin{table}[t]
\centering
\caption{faNN test results (45 cases, $10^6$ nodes each): $\relltwo$ and pooled $R^2$ per
channel, all models trained through the same pipeline. Bold: best per column.}
\label{tab:fann_models}
\footnotesize
\setlength{\tabcolsep}{4pt}
\begin{tabular}{@{}lrrrrrrr@{}}
\toprule
Model & Params (M) & $V_x$ & $V_y$ & $V_z$ & $p$ & $T$ & $\rho$ \\
\midrule
\multicolumn{8}{@{}l}{$\relltwo$} \\
Transolver & 6.12 & 0.1521 & 0.2672 & 0.4049 & 0.0180 & 0.0072 & 0.0160 \\
AB-UPT & 6.05 & 0.1538 & 0.2088 & 0.3447 & 0.0160 & 0.0064 & 0.0143 \\
GeoTransolver & 6.16 & 0.1390 & 0.2389 & 0.3762 & 0.0166 & 0.0066 & 0.0147 \\
\gtcs{} & 6.16 & \textbf{0.1218} & \textbf{0.1984} & \textbf{0.2582} & \textbf{0.0150} & \textbf{0.0057} & \textbf{0.0135} \\
\midrule
\multicolumn{8}{@{}l}{$R^2$} \\
Transolver & & 0.923 & 0.891 & 0.795 & 0.922 & 0.878 & 0.923 \\
AB-UPT & & 0.925 & 0.928 & 0.850 & 0.939 & 0.899 & 0.938 \\
GeoTransolver & & 0.938 & 0.911 & 0.824 & 0.936 & 0.898 & 0.937 \\
\gtcs{} & & \textbf{0.949} & \textbf{0.930} & \textbf{0.912} & \textbf{0.942} & \textbf{0.909} & \textbf{0.939} \\
\bottomrule
\end{tabular}
\end{table}

Table~\ref{tab:fann_models} lists the four models. \gtcs{} has the lowest error and the
highest $R^2$ on all six fields. Transolver is less accurate than both GeoTransolver models
on all six fields. AB-UPT lies between the GeoTransolver baseline and \gtcs{} on five fields
and is the least accurate model for $V_x$. Paired against \gtcs{} on the 45 test cases,
Transolver has a higher error by 18--57\% (every 95\% interval excludes zero; \gtcs{} is
better on 96--100\% of the cases), and AB-UPT by 26.2\% for $V_x$ (95\% interval
23.1--29.3\%), 5.3\% for $V_y$ (2.3--8.2\%), 33.5\% for $V_z$ (31.3--35.7\%), 6.3\% for $p$
(1.8--10.4\%), 12.2\% for $T$ (8.5--15.7\%) and 5.9\% for $\rho$ ($-0.4$ to $+10.8\%$, not
significant), with \gtcs{} better on 76--100\% of the cases. The two reference models fall
behind in different places. Transolver's deficit is largest at the gated nodes ($+22$ to
$+79\%$, against $+9$ to $+21\%$ at the other nodes), where the switch acts. AB-UPT's
deficit at the gated nodes is large for $V_x$ and $V_z$ ($+33\%$ and $+42\%$) but not
significant for $V_y$, $p$ and $\rho$: for these fields AB-UPT is within a few per cent of
\gtcs{} in the first 0.1~mm from the walls ($V_y$ 3.0\% better) and falls behind further
out ($+14$ to $+21\%$ beyond 1~mm), and its deficit is larger on geometries unseen in
training (for example $p$ $+13.0\%$ against $+1.7\%$ on seen geometries). No published
results exist for this split; the official test set of faNN has no released solutions.

\subsection{Paired comparison with the baseline}

The switch lowers the relative error of all six fields: $V_x$ by 12.3\%, $V_y$ by 17.0\%,
$V_z$ by 31.4\%, $p$ by 9.3\%, $T$ by 13.6\% and $\rho$ by 7.8\%. All intervals exclude zero,
and 44 of the 45 test cases improve in every channel (all 45 for $V_z$). The pooled $R^2$ of
$V_z$ rises from 0.824 to 0.912; for $p$, $T$ and $\rho$ the per-case gains
are significant but the pooled $R^2$ gains are not ($P(\text{better})=0.66$--$0.86$),
because the pooled squared error of the non-gated nodes rises slightly for these channels.

\begin{figure}[p]
\centering
\includegraphics[width=0.97\textwidth]{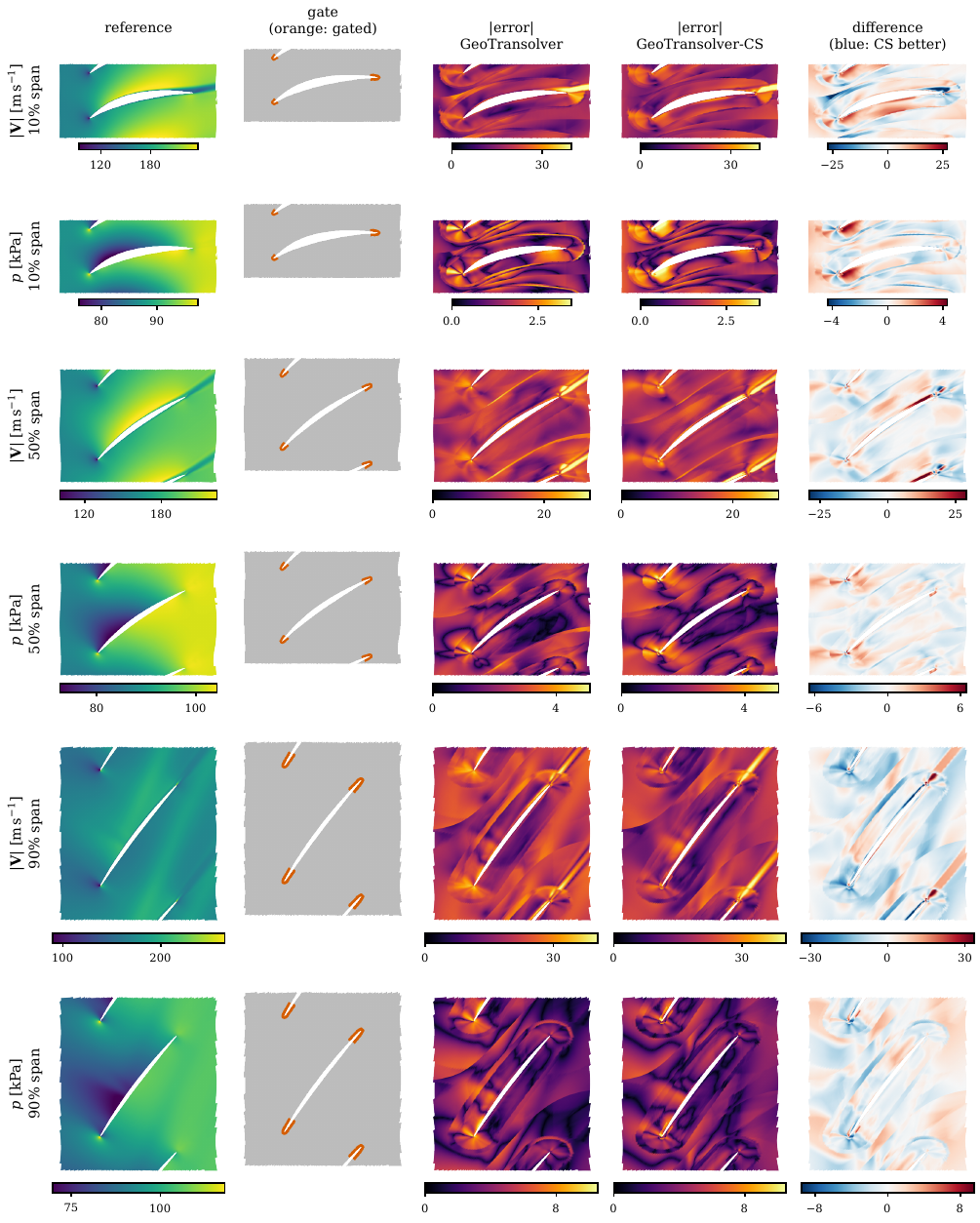}
\caption{faNN test case g011\_sample\_295, the case with the median paired change ($V_x$,
$V_y$, $V_z$ $-11.6\%$, $-13.6\%$, $-31.1\%$; $p$ $-12.6\%$; $T$ $-17.3\%$; $\rho$
$-11.7\%$ over all its nodes), on surfaces of constant span at 10, 50 and 90\% of the local
hub-to-casing distance, unrolled ($x$ horizontal, $r\theta$ vertical; one passage and parts
of its periodic copies, from half an axial chord upstream of the blade to half a chord
downstream; white: blades). Rows: velocity magnitude (errors: norm of the error vector)
and pressure at each span. Columns as in Fig.~\ref{fig:contours_carbench}.}
\label{fig:contours_fann}
\end{figure}

The gain is where the switch acts. The gated nodes, 23\% of the nodes with 54--75\% of the
baseline's squared error, improve by 22\%, 22\%, 41\%, 14\%, 20\% and 12\% in the six
channels and account for 92 to over 100\% of the reduction of the squared error. At the
other nodes the velocity improves slightly but significantly (2.2--7.6\%), and $p$, $T$ and
$\rho$ do not change significantly. Geometries unseen in training gain more than seen ones in
every channel (for example $V_x$ $-14.0\%$ against $-10.9\%$, $p$ $-12.5\%$ against
$-7.0\%$, $\rho$ $-11.5\%$ against $-5.0\%$), and all 22 unseen-geometry cases improve.
Figure~\ref{fig:contours_fann} shows the test case with the median paired change on
surfaces of constant span at 10, 50 and 90\% of the hub-to-casing distance, cut from the
structured mesh. Away from the hub and the casing the gate marks only the nodes around the
leading and trailing edges of the blade, 13--16\% of the drawn points. On these
mid-passage surfaces the effect of the switch is mixed. In the drawn windows the errors of
$V_x$ and $V_y$ fall by 11--13\% at 10 and 90\% span, while at mid-span the error of $V_x$
rises by 8\% and that of $V_z$ falls by 7\%; the errors of $p$ and $\rho$ rise by 14--20\%
at 10 and 50\% span and fall slightly at 90\% span. The gain of this case lies nearer the
walls, within 1~mm of which lie 58\% of the nodes and 79\% of the baseline's squared error
(Section~\ref{sec:fann:gate}), a region these surfaces barely sample. This agrees with the
paired statistics above, which place the gain at the gated nodes and find no significant
change of $p$, $T$ and $\rho$ elsewhere. The figure also shows that neither model is
periodic: across the periodic boundaries of the passage, where the reference is
continuous, the errors of both models jump by up to about 25~m\,s$^{-1}$. This could be improved further by enforcing periodicity as a hard constraint at the encoding stage. 

\section{Discussion}
\label{sec:discussion}

\subsection{When does the switch help?}

\begin{figure}[t]
\centering
\includegraphics[width=0.75\textwidth]{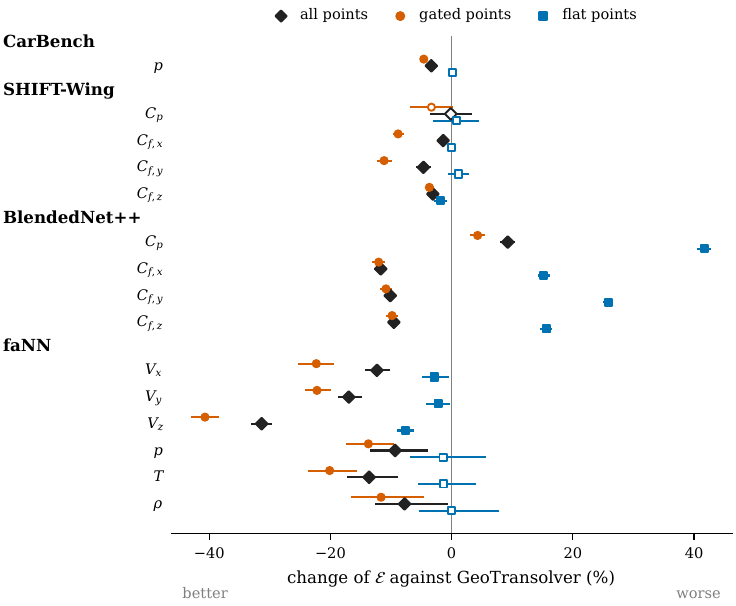}
\caption{Paired changes of $\relltwo$ of \gtcs{} against GeoTransolver on the 15
dataset--channel pairs, at all points and separately at gated and flat points, with 95\%
bootstrap intervals over the test cases; hollow markers: the interval includes zero.}
\label{fig:paired}
\end{figure}

Figure~\ref{fig:paired} collects the paired changes of all fifteen dataset--channel pairs,
and Table~\ref{tab:selectivity} sets them against the statistics of the gate. The switch
lowers the error in thirteen pairs, leaves SHIFT-Wing pressure unchanged and degrades
BlendedNet++ pressure. In every dataset the gated points carry a disproportionate share of
the baseline's squared error, but the gate's selectivity differs by an order of magnitude.

\begin{table}[t]
\centering
\caption{Gate selectivity and outcome. Baseline SSE: share of the baseline's squared error
at gated points (test, ranges over channels).}
\label{tab:selectivity}
\small
\begin{tabular}{@{}lrrrl@{}}
\toprule
Dataset & \begin{tabular}[b]{@{}r@{}}Separability\\ $\eta$\end{tabular}
 & Share gated
 & \begin{tabular}[b]{@{}r@{}}Baseline\\ SSE\end{tabular}
 & Change of $\relltwo$ \\
\midrule
faNN & 0.96 & 23\% of nodes & 54--75\% & $-7.8$ to $-31.4\%$ \\
CarBench & 0.79 & 44\% & 79\% & $-3.4\%$ \\
SHIFT-Wing & 0.78 & 7.9\% & 17--73\% & $C_p$ n.s.; \\
 & & & & $\vect{C}_f$ $-1.4$ to $-4.7\%$ \\
BlendedNet++ & 0.93 & 66\% & 93.5--99\% & $C_p$ $+9.3\%$; \\
 & & & & $\vect{C}_f$ $-9.5$ to $-11.7\%$ \\
\bottomrule
\end{tabular}
\end{table}

Two conditions seem to be needed. The first is that fine geometry carries information that
the baseline lacks where its error is. This holds on CarBench, where the controls show that
neither the sampled points nor the raw full-mesh vertices suffice, and on faNN, where the
near-wall boundary layer over curved blade and hub surfaces is resolved by wall vertices
far denser than the flow nodes the model sees. The second is that the gate is selective:
it should mark a minority of points that hold most of the error, so that the small balls
replace coarse scales only where the coarse scales are of little use. On faNN, CarBench
and SHIFT-Wing the gate marks 8--44\% of the points; on BlendedNet++ it marks two thirds.
On BlendedNet++ the gate could not be made selective by raising its threshold
(Fig.~\ref{fig:errorlocation}): ranked by bending, the most strongly bent 20\% of the
vertices carry only 6\% of the baseline's squared pressure error and 12\% of its
skin-friction error, less than their share, and the error lies at moderately bent vertices.
On the other datasets the most strongly bent 20\% of the points carry about two to three
times their share (51\% of the error on CarBench).

\subsection{The BlendedNet++ pressure degradation}

On BlendedNet++ the flat points degrade although their inputs are identical to the
baseline's. The degradation is specific to the switch inside GeoTransolver, and Transolver with the switch, which uses the same gate
and the same small balls, lowers the flat-point errors by 11--19\%
(Section~\ref{sec:bn:backbone}). The change must therefore come through the weights shared
by all points: the slice assignment and attention of the backbone, and the MLPs that follow
the local features. When two thirds of the points, including most of the leading and
trailing edges, tips and thin outer wings, see small-ball features in place of two native
scales, the shared layers adapt to that majority. We first suspected the thin body: the
bending ball of 81\% of the gated points and the small balls of 61\% of them reach the
opposite surface, whose normals oppose the centre's and whose pressure can differ strongly.
The
Transolver result rules this out as a sufficient cause, since the same small balls, added
to the tokens instead of replacing native scales, improve every region. What remains
specific to \gtcs{} is the replacement of two native scales at two thirds of the points,
and the GeoTransolver backbone that reads them. Two properties of the dataset may make that
replacement costly: the gated points carry almost all of the squared error, so the training
signal is dominated by them, and the test set lies partly outside the training envelope, so
that a shift of the shared representation is not corrected by validation. Skin friction,
whose error is concentrated at gated points even more strongly, still improves by about
10\%.

Why pressure suffers and skin friction does not, we can only answer with a hypothesis.
In subsonic flow the pressure field is elliptic: in the incompressible limit it obeys a
Poisson equation whose source is the whole velocity field, so the surface pressure at a
point depends on the shape of the body far from it, which the coarse scales $r_4$ and
$r_5$ sample, however one-sidedly (\ref{app:neighbourhoods}). Skin friction is set mainly
by the near-wall flow, which the small balls describe. Replacing the coarse scales would
then cost pressure more than skin friction, as observed at the gated points ($C_p$
$+4.3\%$, $\vect{C}_f$ $-9.8$ to $-12.0\%$; Table~\ref{tab:bn_paired}). The hypothesis
explains which channel suffers first, not why only this dataset suffers: on CarBench,
with 44\% of the points gated, the switch lowers the pressure error by 3.4\%. What sets
BlendedNet++ apart is the replacement at a majority of the points, in agreement with the
Transolver result, where the same small balls are added rather than substituted and the
pressure error falls by 21.8\%. We have not tested the hypothesis, for example by
replacing other scales or by training separate models for pressure and skin friction.

The test predictions locate the change (pooled errors by region, 95\% intervals from
resampling cases). At flat points the pressure error of \gtcs{} rises by 39--41\% whether
the opposite surface is 10--20~mm away or farther, and by 34--59\% at every distance from
the nearest gated point, 40\% beyond 100~mm; the skin-friction errors rise by 9.5--32\% at
every distance as well. The flat-point degradation is therefore tied neither to the thin
parts of the body nor to the neighbourhood of the gated points: it is spread over the
whole surface, as a change of the shared weights would be. Transolver with the switch
lowers the flat-point pressure error at every distance from the gated points, from 7\%
next to them to 23\% beyond 100~mm. At the gated points, the thin body does matter
inside GeoTransolver: the pressure error of \gtcs{} rises by 7--12\% where the opposite
surface lies within 20~mm and does not rise where it is farther ($-1.4\%$), and the
skin-friction gains come from the thinnest parts, with the opposite surface within 3~mm
($-10\%$, $-4\%$, $-19\%$ for the three components), and from gated points with no
opposite surface within 20~mm ($-14\%$, $-17\%$, $-5\%$); in between, for 52\% of the
gated points, the changes lie between $-5\%$ and $+9\%$. Transolver with the switch, with
the same small balls, improves every channel in every one of these bins ($-3$ to
$-27\%$). The opposite surface thus costs accuracy where the small balls replace native
scales, at the gated points, but the larger loss, at the flat points, is uniform.
Inside GeoTransolver, adding the small-ball features instead of replacing two native scales,
as on Transolver, is the natural remedy; a stricter bending threshold is not, since on this
dataset the most strongly bent vertices carry little of the error. 

\subsection{Mesh adaptation and information leakage}

On SHIFT-Wing the surface meshes are adapted to the solution, refined where the flow has
sharp features such as shocks \citep{shiftwing}, so the density of the full mesh, which the
small balls read, may encode the position of shocks. The pressure gain at
gated points appears only in the transonic cases, which have shocks, and could be partly
due to this. The skin-friction gains are equal at Mach 0.5 and 0.85 and are not explained
by it. On the other datasets the meshes do not depend on the solution. The DrivAerNet++
meshes of CarBench are generated by snappyHexMesh with fixed, geometry-based refinement
regions \citep{elrefaie2024drivaernetpp}, and those of BlendedNet++ by a scripted Pointwise
procedure with a fixed wall spacing \citep{blendednetpp}. All faNN cases share one
structured multi-block mesh topology with the same 9,806,346 nodes, and all operating
points of a geometry have identical wall nodes, which an adapted mesh would not. On
CarBench the vertex spacing is moreover the same at bent and flat points (median $d_8$
1.3~cm in both), so the gate and the balls read geometry only.

\subsection{Training noise}
\label{sec:disc:runs}

The changes at points where the switch is inactive offer an estimate
of training noise: on CarBench the flat-point error changes by $+0.0001$ (not
significant), on SHIFT-Wing by up to $\pm2\%$. Differences between full-geometry variants of a
few tenths of a per cent, such as the switch against applying the small balls everywhere
on CarBench, are within this scale; the main effects reported here, 3--31\% with most test
cases moving in the same direction, are well beyond it. The
gains on BlendedNet++, 20--25\% with 88--94\% of the cases better, are about ten times the training-noise
scale estimated above, but that scale was measured on other datasets, and part of the
gain, in particular at flat points, may come from the run rather than from the switch.

\subsection{Cost}

The switch adds 2,560 parameters (5,120 on faNN, with separate encoders for the flow and
wall paths). With neighbour lists precomputed from geometry it costs a few per cent of the
step time on CarBench (0.060~s against about 0.057~s) and nothing measurable on SHIFT-Wing
and faNN;
computing the neighbours on the GPU in every step, as on BlendedNet++, nearly doubles the
step time (0.17--0.18~s against 0.09--0.11~s). The dense control, which gives the native
model the same raw geometry, is five times slower per step and less accurate.
Table~\ref{tab:cost} lists the costs of all models.
\section{Conclusions}
\label{sec:conclusions}

Geometry-aware transformer surrogates encode local geometry at radii fixed in advance,
identically at every point. We showed that this uniform encoding overlooks where the
prediction fails: the error of GeoTransolver concentrates where the wall bends, and a
bending indicator computed from the normals of the full CFD mesh, with an Otsu threshold
fitted on training geometry, finds these points far better than point density. The
curvature switch turns this diagnosis into a method. It decides from the geometry alone,
point by point, where to encode the geometry at a finer scale, routes the full mesh to the
bent points as two small neighbourhood balls, in place of two redundant coarse scales of
GeoTransolver (0.04\% extra parameters) or added to the tokens of Transolver, and leaves
the inputs of all other points unchanged. The multi-scale encoding thus adapts to the local
geometry instead of being fixed in advance; to our knowledge, no previous geometry-aware
transformer surrogate makes this choice from the geometry alone.

Inside GeoTransolver the switch lowered the per-case relative error by 7.8--31.4\% for all
six volume fields of an axial-fan passage, where 44 of 45 test cases improved in every
field, by 9.5--11.7\% for blended-wing-body skin friction, by 1.4--4.7\% for wing-body
skin friction and by 3.4\% for car surface pressure, the best result under the CarBench
protocol for a variant that reads the full-resolution mesh. In every dataset the gain came
from the gated points: it appears when the fine geometry is delivered as small balls where
the wall bends.

The switch is not tied to one backbone. Added to the tokens of Transolver, which has no
local geometric features, it lowered the gated-point skin-friction errors on SHIFT-Wing by
1.8--6.0\% and every error on BlendedNet++ by 20--25\%. Against Transolver and AB-UPT
trained through the same pipeline, and against the CarBench models, a switched model was
the most accurate in 14 of the 15 dataset--channel pairs: \gtcs{} on CarBench and on all
six fields of faNN, Transolver with the switch for skin friction on SHIFT-Wing and for
every channel on BlendedNet++. The only exception is wing-body pressure, where plain
Transolver remains the most accurate model; there the backbone sets the accuracy for
pressure, and the switch adds local accuracy for skin friction where the wall bends.

Inside GeoTransolver the switch degraded blended-wing-body
pressure, where the gate marked two thirds of the points of a thin body. The same small
balls, added to the tokens of Transolver instead of replacing two native scales, improved
every channel there, so the failure belongs to the replacement of native scales at a
majority of the points rather than to the small balls: the gate must stay selective where
it replaces native features. More broadly, the results suggest that geometry-aware neural
operators should decide where to spend local geometric detail rather than spend it
uniformly at fixed scales. Natural extensions are the switch inside other backbones such
as AB-UPT, and gates learned from the error map of a previously trained baseline rather
than from geometry alone, a form of adaptive refinement of the surrogate's inputs.

\section*{CRediT authorship contribution statement}
\textbf{Zhihui Li:} Conceptualization, Methodology, Supervision (lead), Writing -- original draft,
Writing -- review \& editing. \textbf{Yuling Han:} Software. \textbf{Zhibin Yu:} Supervision (supporting).

\section*{Declaration of competing interest}
The authors declare that they have no known competing financial interests or personal
relationships that could have appeared to influence the work reported in this paper.

\section*{Data and code availability}
All four datasets are publicly available: DrivAerNet++ through CarBench
\citep{elrefaie2024drivaernetpp,carbench}, SHIFT-Wing on Hugging Face \citep{shiftwing},
BlendedNet++ on Harvard Dataverse \citep{blendednetpp} and faNN on Hugging Face
\citep{fann}. A reference implementation of the curvature switch --- the bending indicator
and its Otsu gate, the small-ball features, the switch inside GeoTransolver and on the
tokens of Transolver, and the paired bootstrap evaluation --- with tests and a worked
example will be made publicly available at \url{https://github.com/zhihuili9/Curvature_switch}
under the Apache License 2.0 upon publication of this article. The
experiments used the GeoTransolver and Transolver implementations of NVIDIA PhysicsNeMo
\citep{physicsnemo}; the preprocessing, training and evaluation scripts are available from
the corresponding author on reasonable request.

\section*{Acknowledgements}
The authors acknowledge the use of resources provided by the Isambard-AI National AI
Research Resource (AIRR). The computations were carried out within the AIRR project
AIRR-GW-2026-07-01. We also thank Luminary Cloud for sharing the complete SHIFT-Wing dataset.

\appendix
\section{Native neighbourhood statistics}
\label{app:neighbourhoods}

\begin{table}[H]
\centering
\caption{What the native ball queries return on CarBench (radii in normalised units,
distances in metres).}
\label{tab:neigh}
\small
\begin{tabular}{@{}rrrrrr@{}}
\toprule
Radius & $K$ & \begin{tabular}[b]{@{}r@{}}Median\\ distance\end{tabular}
 & \begin{tabular}[b]{@{}r@{}}Self-\\ return\end{tabular}
 & \begin{tabular}[b]{@{}r@{}}Nearest\\ share\end{tabular}
 & \begin{tabular}[b]{@{}r@{}}Mean unit\\ offset\end{tabular} \\
\midrule
0.01 & 4 & 0.044 & 87\% & 81\% & $\approx\vect{0}$ \\
0.05 & 8 & 0.23 & 0\% & 0.4\% & $(-0.26,-0.25,-0.43)$ \\
0.25 & 16 & 1.26 & 0\% & 0.2\% & $(-0.54,-0.34,-0.33)$ \\
1.0, 2.5, 5.0 & 64--256 & $\approx1.9$ & 0\% & -- & $\approx(-0.5,-0.3,-0.2)$ \\
\bottomrule
\end{tabular}
\end{table}

Table~\ref{tab:neigh} reports what GeoTransolver's ball queries return on 300 CarBench
training cars (10,000 points each), with the hash-grid (Warp) backend of PhysicsNeMo
v2.2.2, which keeps the first $K$ points found within the radius. Self-return is the share
of queries whose returned neighbours include the query point itself; a ball around a point
always contains its centre, so a local query should return it every time. Nearest share
is the share of the returned points that are among the $K$ points nearest to the query; it
would be 1 for an exact $K$-nearest-neighbour query and is small when the query returns
points from all over the ball rather than the closest ones. The mean unit offset is the
average of $(\vect{p}_j-\vect{x})/|\vect{p}_j-\vect{x}|$, the direction from the query to
its neighbours: close to zero for neighbours spread around the query, far from zero when
they all lie on one side. The test split gives the same values. For
reference, the median distance to the 8 nearest sampled points is 6.2~cm.

\section{Implementation details and cost}
\label{app:implementation}

Table~\ref{tab:cost} gives the number of parameters, the training step time and the GPU
memory of every model on each dataset.

\begin{table}[H]
\centering
\caption{Parameters, training step time and GPU memory on one GH200 (effective batch 8
through gradient accumulation). Step time: median time per optimiser micro-step over the
first 3,000 logged steps of a training job (warm-up excluded); memory: largest memory
reserved by the PyTorch caching allocator in those steps, which includes the training split
held on the GPU and depends on caching and fragmentation. Ranges: different training jobs
of the same run.}
\label{tab:cost}
\small
\begin{tabularx}{\textwidth}{@{}l>{\raggedright\arraybackslash}Xrrr@{}}
\toprule
Dataset & Model & Parameters & s/step & Memory (GB) \\
\midrule
CarBench & GeoTransolver & 6,159,781 & 0.057$^{b}$ & --$^{b}$ \\
 & \gtcs{} & 6,162,341 & 0.060 & 29.6 \\
 & GeoTransolver, full-mesh geometry & 6,159,781 & 0.28 & 49.8 \\
SHIFT-Wing & GeoTransolver & 6,161,640 & 0.32--0.34 & 33.1 \\
 & \gtcs{} & 6,164,200 & 0.32 & 33.3 \\
 & Transolver & 6,117,988 & 0.18 & 22 \\
 & AB-UPT & 6,045,124 & 1.85 & 22 \\
 & Transolver + \cs{} & 6,149,668 & 0.19 & 22.4 \\
BlendedNet++ & GeoTransolver & 6,161,640 & 0.09--0.11 & 80--94 \\
 & \gtcs{} & 6,164,200 & 0.17--0.18 & 49.0--50.5 \\
 & Transolver & 6,117,988 & 0.03 & 21 \\
 & AB-UPT & 6,045,124 & 0.20 & 23 \\
 & Transolver + \cs{} & 6,149,668 & 0.12$^{a}$ & 35.6$^{a}$ \\
faNN & GeoTransolver & 6,162,538 & 0.94 & 88.8 \\
 & \gtcs{} & 6,167,658 & 0.94 & 92.4 \\
 & Transolver & 6,118,886 & 0.57 & 49 \\
 & AB-UPT & 6,045,510 & 3.74 & 48.5 \\
 \bottomrule
\end{tabularx}

\smallskip
\footnotesize $^{a}$ Per GPU, trained on four GPUs with two accumulation steps each; on one
GPU 0.09--0.21~s per step in a 16-case test run. $^{b}$ Step time noted during training; the
training log with the memory readings was not kept.
\end{table}

\paragraph{Preprocessing}
For each case, the bending indicator is computed at every query point from the full-mesh
vertices within $\rho$ (exact radius search on a $k$-d tree); for CarBench and SHIFT-Wing
the 32 nearest full-mesh vertices of every point and the five geometric quantities of
Eq.~\eqref{eq:edge} (relative position, $\vect{n}_i\cdot\vect{n}_j$, elevation sine) are
stored in half precision; for BlendedNet++ they are recomputed on the GPU in each forward
pass by an exact chunked search; for faNN they are stored for gated nodes and bent wall
vertices. The faNN domain is one of the 14 blade passages, bounded by periodic surfaces;
a point near a periodic surface has neighbours in the adjacent passage, so the bending and
the neighbour searches use the walls together with two copies of them rotated by
$\pm2\pi/14$ about the axis. Coincident vertices at part
seams are skipped. Normals with zero length are repaired by the nearest valid normal.
Gate thresholds, scales and radii are fitted on training geometries only and stored in a
profile that is checked at training and evaluation time.

\paragraph{Data handling}
All cases of a split are held in GPU memory. The per-case geometry arrays of the switch
(bending, gate, neighbour lists) are attached to each case when the data loader returns it
for a training or evaluation step, so that they travel with the case's points; the
extractor verifies at every forward pass that the points it receives are those of the
stored arrays. Evaluation scores
every stored point (surface datasets) or every stored node in chunks of 200,000 (faNN),
reassembled in stored order and checked against the stored targets.

\paragraph{Span-wise contours of faNN}
The surfaces of Fig.~\ref{fig:contours_fann} are cut from the full structured mesh, whose
grid index $j$ runs from the hub to the casing. With the span fraction
$s=(r-r_{\mathrm{hub}}(x))/(r_{\mathrm{cas}}(x)-r_{\mathrm{hub}}(x))$, the surface $s=s^*$
crosses each $j$-line between two nodes, and fields are interpolated linearly in $s$
between them; neighbouring $j$-lines of a block give the triangles. Both models predict
these nodes (about 195,000) with the same context: one of the evaluation chunks of 200,000
stored nodes, to which 2,048 randomly chosen nodes are appended at a time. The appended
nodes change the predictions at the context points by 1--3\% of their error, and the
errors at the context points agree with the evaluation of this case to within about 2\%.

\section{AB-UPT re-implementation}
\label{app:abupt}

We re-implemented the surface-only AB-UPT of CarBench in plain PyTorch, layer by layer:
rotary position embeddings for head dimension 64 from three coordinates; a geometry branch
with supernode pooling (relative-position messages through a sine--cosine embedding of the
offset and its length, an MLP, a mean over neighbours, concatenation with the supernode's
own position embedding and a linear projection) followed by one transformer block; a field
branch in which every output point is embedded by a sine--cosine position embedding and an
MLP, passed through one perceiver block that cross-attends to the geometry tokens and
eleven anchor-attention blocks, in which the first 16,384 tokens (anchors) attend to each
other and all remaining tokens attend to the anchors only; and a linear decoder. Width 192,
three heads, MLP ratio 4, truncated-normal initialisation. Reconstructed in CarBench's
configuration (positions only, one condition, four outputs) the model has 6,006,532
parameters, matching the 6.01~M reported by CarBench.

Our adaptations, identical on every dataset, are: (i) supernode pooling from the 32 nearest
geometry points, a mode of the original module, instead of a radius query; (ii) the
per-point inputs other than the position (normals; wall distance and direction) enter
each output token through a linear map, and the global inputs through a two-layer MLP,
both added to the token embedding; (iii) normalised coordinates are mapped affinely from
$[-1,1]$ to $[0,1000]$, the range for which AB-UPT's positional encodings are designed;
(iv) geometry points, supernodes and anchors are drawn at random in training and from a
fixed seed at evaluation, and every point is predicted once, as an anchor or as a query.
A test suite checks the nearest-neighbour search against brute force, the parameter count,
gradients to every parameter, deterministic evaluation, and that changing a query point's
inputs changes only that point's output while changing an anchor's changes others.

\section{Hyperparameters}
\label{app:hyper}

\begingroup
\setlength{\intextsep}{0pt}%
\begin{table}[H]
\centering
\caption{Training settings common to all models.}
\label{tab:hyper}
\small
\begin{tabularx}{\textwidth}{@{}l>{\raggedright\arraybackslash}X@{}}
\toprule
Setting & Value \\
\midrule
Optimiser & Adam, learning rate $10^{-3}$, no weight decay (AB-UPT: AdamW, $10^{-4}$, $10^{-4}$) \\
Schedule & step decay $\times0.1$ every 50 epochs \\
Epochs & up to 200, early stopping with patience 50 on validation loss \\
Effective batch & 8 cases (1 GPU, 8 accumulation steps) \\
Gradient clipping & 1.0 \\
Loss & mean squared error on normalised targets \\
Precision & float32 \\
Seed & 0 \\
\bottomrule
\end{tabularx}
\end{table}
\endgroup

\clearpage
\bibliographystyle{elsarticle-harv}
\bibliography{references}

\end{document}